\documentclass[10pt, 
aps,
prx,
twocolumn,
superscriptaddress,
noeprint,
longbibliography,
nofootinbib
]{revtex4-2}
\usepackage{graphicx} 
\usepackage{mathtools,amssymb}
\usepackage[normalem]{ulem}
\usepackage{braket}
\usepackage[dvipsnames]{xcolor}
\usepackage[
    colorlinks=true,
    linkcolor=BrickRed,
    citecolor=MidnightBlue,
    urlcolor=MidnightBlue,
    bookmarks=true,
    bookmarksopen=true,
    bookmarksnumbered=true
]{hyperref}

\begin{document}

\title{Local noise induces ultraslow-spreading probability plateaus in localized chains}

\author{Christopher Ong}
\affiliation{Max Planck Institute for the Physics of Complex Systems,
  N\"othnitzer Str. 38, 01187 Dresden, Germany}
\affiliation{Oriel College, University of Oxford, Oxford OX1 4EW, United Kingdom}

\author{Tal\'ia L. M. Lezama}
\affiliation{Technische Universit\"at Dresden, 01062 Dresden, Germany}

\author{Roderich Moessner}
\affiliation{Max Planck Institute for the Physics of Complex Systems,
  N\"othnitzer Str. 38, 01187 Dresden, Germany}

\author{Masudul Haque}
\affiliation{Max Planck Institute for the Physics of Complex Systems,
  N\"othnitzer Str. 38, 01187 Dresden, Germany}
\affiliation{Institut f\"ur Theoretische Physik, Technische Universit\"at Dresden, 01062 Dresden, Germany}

\begin{abstract}

We study a quantum particle on a one-dimensional lattice with localized eigenstates, driven by a fluctuating potential at a single site. The noise-averaged probability distribution develops a nearly flat plateau around the noisy site that expands logarithmically or slower.  This behavior is robust across Anderson, Aubry-André-Harper and Wannier-Stark lattices, and across different noise types. For Gaussian white noise, we describe the dynamics with a Lindblad equation. Using a classical master equation (CME) approximation, we derive closed-form long-time expressions for the probability profiles and the leading coefficients of the spreading laws.
Exponentially localized eigenstates give logarithmic spreading, while the factorial tails of Wannier-Stark eigenstates lead to asymptotically slower spreading. We verify these CME predictions against exact Lindblad dynamics  and clarify how deviations are related to eigenstate coherences.
We provide complementary insights into the spreading dynamics using the Lindbladian spectrum: nonoscillatory relaxation modes can be associated with localized eigenstates at different distances from the noisy site, and the spacing of the real Lindbladian eigenvalues reflects the ultraslow spreading dynamics.
For the Stark model, analytical relaxation rates derived from the CME match the corresponding Lindbladian rates. Going beyond white noise, we also show how temporal noise correlations further slow the spreading.  Finally, we develop and present an additional visual perspective on the spreading dynamics via snapshots of the matrix elements of the time evolution operator.

\end{abstract}

\maketitle

\section{Introduction}

Time-dependent noise acting on a quantum system can drive transitions between its energy eigenstates, contributing to relaxation and decoherence~\cite{anderson1954,klauder1962,callen1951,clerk2010}.
In systems with localized eigenstates, such perturbations can also promote transport that would otherwise be suppressed~\cite{evensky1990,moix2013,znidaric2013, MedvedyevaProsenZnidaric_PRB2016_influence, WuEckardt2019Stark, Lacerda2021, Lezama2021LogarithmicNoiseInduced, Langlett2023,Jacob2024DephasingAssisted, Bhakuni2024NoiseInducedAAH}.
One-dimensional lattices, where single-particle localization can arise from disordered, quasiperiodic, or linear potentials~\cite{anderson1958,aubry1980,wannier1960}, provide a natural setting to investigate how transport and relaxation depend on the structure of localized eigenstates and on the spatial distribution and temporal correlations of noise.
These forms of localization have been realized experimentally using ultracold atoms and superconducting quantum processors~\cite{billy2008,roati2008,guo2021}, while experiments across different platforms have demonstrated that controlled noise can substantially modify transport~\cite{klappauf1998,levi2012,derrico2013,viciani2015,an2017,maier2019}. 
Noise acting throughout a tight-binding lattice can induce diffusive transport~\cite{evensky1990,moix2013,amir2009,HakenStrobl1973,Znidaric2010,Bhakuni2024NoiseInducedAAH,Ishiyama2025,Bhat2025}, irrespective of whether the eigenstates are localized or not.  Temporal noise can also induce (possibly transient) subdiffusive transport \cite{gopalakrishnan2017, taylor2021, turkeshi2022}.
Our interest here is a fluctuating potential applied to a \emph{single} lattice site.  For such local dephasing, in the Anderson insulator and in the localized phase of the quasiperiodic Aubry-Andr\'e-Harper (AAH) model, density excitations were found to spread logarithmically  \cite{Lezama2021LogarithmicNoiseInduced, Bhakuni2024NoiseInducedAAH}. In this work, we present a detailed analysis of the effect of local noise on a quantum particle in a localized lattice, treating in particular the cases of AAH and Stark models so that the role of the shapes of localized eigenstates can be contrasted.  We present analytical expressions for the spreading wavepacket profile, and provide complementary insights through studies of the Lindbladian spectrum and of snapshots of the time evolution operator.   

\begin{figure}[t]
    \centering
    \includegraphics[width=\columnwidth]{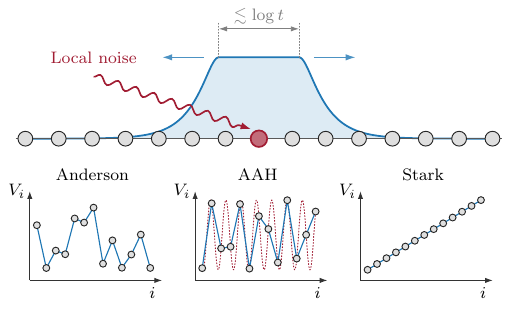}
    \caption{Schematic of noise-induced spreading. The lattice has localized eigenstates due to onsite potentials that are disordered (Anderson), quasiperiodic (AAH), or linear (Stark). A single particle is initially placed at the central site. When a fluctuating potential acts at the central site (red), the particle's probability profile (blue) develops a flat central plateau that broadens ultraslowly across the lattice. The shape of the tails of the probability profile depends on the lattice model: exponential (Anderson and AAH), or factorial (Stark).}
    \label{fig:system_schematic}
\end{figure}    
 
\begin{figure}[!t]
    \centering
    \includegraphics[width=\columnwidth]{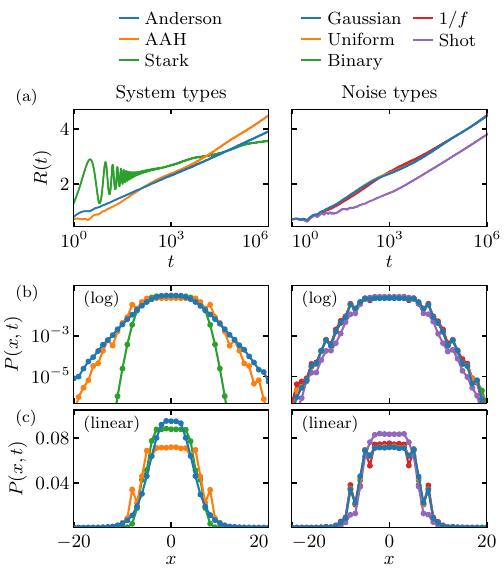}
    \caption{
Noise-induced spreading across different localized models (left) and across different noise types (right, for the AAH model). (a) RMS displacement $R(t)$, which grows ultraslowly (logarithmically or sublogarithmically) in all cases. (b,c) Noise-averaged probability profiles $P(x,t)$ at $t=10^6$, shown on (b) logarithmic scales and (c) linear scales. Left: Anderson ($\Delta=7.0$), AAH ($W=4.0$) and Stark ($F=1.0$) models under piecewise-constant Gaussian noise. Right: AAH model ($W=4.0$) under Gaussian, uniform, binary, $1/f$, and shot noise [Sec.~\ref{sec:beyond_white_noise}]. The values of $\Delta$, $W$, and $F$ are chosen to give similar plateau widths at $t=10^6$. The plateau heights and widths are inversely related by normalization, as seen most clearly on the linear scale. All panels use $L=500$ and $J=V_0=T=1$; each curve is averaged over $5\times10^4$ realizations of the noise and, for the Anderson and AAH models, of the disorder and phase, respectively.}
\label{fig:system_noise_types}
\end{figure}

Figure~\ref{fig:system_schematic} illustrates the setup. The noise-averaged probability profile of a particle initially localized at the noisy site develops a nearly flat central plateau that expands ultraslowly, that is, more slowly than any positive power of time. Figure~\ref{fig:system_noise_types} shows that the plateau structure and the ultraslow growth of the root-mean-square (RMS) displacement persist across various tight-binding lattices with localized eigenstates and under different types of noise: the phenomenon is broadly robust.

We contrast the AAH and Stark models. For the AAH model in the localized regime, the eigenstates have exponentially decaying envelopes, along with phase-dependent spatial fluctuations~\cite{Ketoja1995SelfSimilarityLocalization}. In contrast, Wannier-Stark eigenstates have factorial tails, with amplitudes known exactly in terms of Bessel functions on an infinite lattice~\cite{wannier1960,weiss2000}. The Anderson model also has eigenstates with exponential envelopes, and thus has qualitatively similar dynamics to the AAH model (Fig.~\ref{fig:system_noise_types}).

For Gaussian white noise, the noise-averaged dynamics is described by a Lindblad equation with local dephasing.  We obtain analytical results by approximating the Lindblad dynamics using a classical master equation (CME), whose transition rates are determined by the eigenstate weights at the noisy site~\cite{Lezama2021LogarithmicNoiseInduced, Bhakuni2024NoiseInducedAAH}.  We derive long-time expressions for the probability profiles and RMS displacement, predicting exponential tails and logarithmic growth $R(t)\sim\log t$ for the AAH model, and factorial tails and asymptotically slower growth $R(t)\sim \log t/\log\log t$ for the Stark model; our derivation also yields the coefficients. In both cases, the expanding plateau determines the leading growth of the RMS displacement.

We assess the quantitative accuracy of CME predictions by comparing them with full Lindblad dynamics. The agreement is excellent for the Stark model.  The CME also captures the main features of the AAH dynamics, but there are important subtleties related to phase averaging, near-degeneracies, and the approximation of the eigenstate weights. 
Since the CME neglects energy-basis coherences, we clarify their role in determining the accuracy and limitations of this approximation.

We also analyze the spectrum of the Lindbladian superoperator, obtaining a complementary view of the dynamical timescales involved. Due to the combination of localized eigenstates and local dephasing, the Lindbladian exhibits nonoscillatory relaxation modes (eigenmodes with real eigenvalues) that are predominantly diagonal in the Hamiltonian eigenbasis and are dominated by a few localized Hamiltonian eigenstates~\cite{AlbertHaqueDutta_arXiV2026_MpembaStark}.
For the Stark model,  exploiting the symmetry of the eigenstate  weights, we derive analytical expressions for the CME decay rates that closely reproduce the corresponding real Lindbladian eigenvalues over many orders of magnitude. 

Beyond Gaussian white noise, we explore the effects of colored noise on the spreading dynamics using a piecewise-constant fluctuating potential. With this setup, it is natural to consider the accumulated unitary propagator at various timesteps.  This analysis provides an additional perspective on the dynamics, in particular yielding an intuitive picture of spreading from other initial positions. 

The paper is organized as follows. Section~\ref{sec:formalism} introduces the models and framework, followed by analytical CME predictions in Sec.~\ref{sec:classical_master_equation}. Section~\ref{sec:comparison_with_quantum_dynamics} compares these predictions with Lindblad dynamics and investigates quantum coherences, while Sec.~\ref{sec:lindbladian_spectra} analyzes the relaxation spectrum. Section~\ref{sec:beyond_white_noise} explores non-Gaussian and colored noise, as well as the accumulated unitary propagator and its eigenphase statistics. Section~\ref{sec:conclusions} presents our conclusions, with additional analytical details in the Appendices.
    
\section{Models and Framework}
\label{sec:formalism}

We introduce the AAH and Stark models in Sec.~\ref{sec:localized_models}, define the local-noise dynamics and the studied observables in Sec.~\ref{sec:noisy_hamiltonian}, and describe the Lindblad approach to the noise-averaged dynamics under Gaussian white noise in Sec.~\ref{sec:lindblad_equation}.

\subsection{Localized models}
\label{sec:localized_models}

We consider a single particle on a one-dimensional
lattice of $L$ sites with open boundaries, described
by the tight-binding Hamiltonian
\begin{equation}
\hat H_0=-J\sum_{i=1}^{L-1}\left(\ket{i+1}\bra{i}+\mathrm{h.c.}\right)+\sum_{i=1}^{L}V_i\ket{i}\bra{i},
\label{eq:tb_hamiltonian}
\end{equation}
where $\ket{i}$ denotes the state with the particle at site $i$, $\hat n_i=\ket{i}\bra{i}$ is the corresponding site-occupation projector, $V_i$ is the onsite potential, and $J$ is the hopping strength. Throughout this work, we set $J=\hbar=1$.

We first consider the quasiperiodic AAH model, with
\begin{equation}
    V_i=W\cos\left[2\pi\beta(i-L/2)+\phi_c\right],
    \label{eq:aah_potential}
\end{equation}
where $\beta=(\sqrt{5}-1)/2$ is the inverse golden ratio, and the phase $\phi_c$, defined relative to the central site $L/2$, is sampled uniformly from $[0,2\pi)$.

For small potential strengths  ($W<2J$), the eigenstates are extended.  At $W=2J$, they are critical and multifractal, and for $W>2J$, they are exponentially localized.  Our interest is in the localized regime, where most eigenstates have a dominant localization center $j$ and an exponentially decaying envelope modulated by spatial fluctuations~\cite{Ketoja1995SelfSimilarityLocalization},
\begin{equation}
    \braket{i|\phi_j} = e^{-|i-j|/\xi}f_j(i),
    \label{eq:aah_eigenstate_form}
\end{equation}
where $f_j(i)$ describes eigenstate- and phase-dependent fluctuations, and 
\begin{equation}
    \xi=\frac{1}{\log[W/(2J)]}
    \label{eq:localization_length}
\end{equation}
is the localization length \cite{bourgain2002}.

Resonances between nearly degenerate localized states can produce additional pronounced peaks~\cite{Znidaric2018InteractionInstability,
Goldstein2011Resonances,Jitomirskaya2024ReflectiveHierarchy}. We focus on $W\geq4$, where the exponential-envelope approximation provides better agreement with the numerical results, although resonances remain possible.

In the Anderson model, the onsite potentials $V_i$ are sampled 
independently from $\mathcal U[-\Delta,\Delta]$. We include this model in 
Figs.~\ref{fig:system_schematic} and \ref{fig:system_noise_types} 
to illustrate the generality of the spreading phenomenology, 
which is qualitatively similar to that of the localized AAH 
model ($W>2J$) due to the exponential localization of the 
eigenstates in both models. One difference is that the Anderson model
has an energy-dependent localization length~\cite{Derrida1984}; we discuss
its implications in Sec.~\ref{sec:conclusions}.

Finally, the Stark model is characterized by a linearly increasing onsite potential,
\begin{equation}
V_i=Fi,
\label{eq:stark_potential}
\end{equation}
where $F$ is the potential gradient, which we take to be positive without loss of generality. The eigenstates are localized for any nonzero $F$. On an infinite lattice, the eigenstate centered at site $j$ has amplitudes given exactly by Bessel functions~\cite{weiss2000,Luban1987LocalizedEigenstates},
\begin{equation}
    \braket{i|\phi_j} = \mathrm{J}_{i-j}\!\left(\frac{2J}{F}\right),
    \label{eq:stark_eigenstate_form}
\end{equation}
where $\mathrm{J}_\nu$ denotes the Bessel function of the first
kind. For large positive integer $\nu$ at fixed $z$,
\begin{equation}
  \mathrm{J}_\nu(z)\simeq\frac{(z/2)^\nu}{\nu!}.
    \label{eq:bessel_factorial_approx}
\end{equation}
Thus, at large distances $r=|i-j|$ from the localization center, the eigenstate amplitudes decay as $|\braket{i|\phi_j}|\simeq(J/F)^r/r!$. The Stark eigenstates therefore have factorial tails, which decay faster than the exponential envelopes of the AAH eigenstates.

\subsection{Local noise and observables}
\label{sec:noisy_hamiltonian}

We apply a fluctuating onsite potential $\eta(t)$ at the central site $L/2$, giving the stochastic Hamiltonian
\begin{equation}
    \hat H(t)=\hat H_0+\eta(t) \hat n_{L/2}.
    \label{eq:noisy_hamiltonian}
\end{equation}
This local perturbation is diagonal in the site basis and induces dephasing upon averaging over noise realizations. We take $L$ to be even, except in Sec.~\ref{sec:lindbladian_spectra}, where odd-length chains with noise at site $(L+1)/2$ are used to exploit the reflection symmetry of the Stark eigenstate weights.

We consider a particle initially localized at the noisy site, $\ket{\psi(0)}=\ket{L/2}$, and characterize its spreading through the ensemble-averaged probability profile $P(x,t)$ and the RMS displacement $R(t)$, defined as
\begin{align}
    P(x,t)&=\left\langle|\psi(x,t)|^2\right\rangle,
    \label{eq:probability_density}\\
    R(t)&=\left[\sum_x x^2P(x,t)\right]^{1/2},
    \label{eq:rms_displacement}
\end{align}
where $x=i-L/2$ ($x \in (-L/2,L/2]$) denotes the displacement from the central site, and $\psi(x,t) = \braket{L/2+x|\psi(t)}$ is the wavefunction amplitude at position $x$. The brackets $\braket{\cdot}$ denote averaging over noise trajectories $\eta(t)$ and, where applicable, over AAH phases $\phi_c$ or Anderson disorder realizations.
For noninteracting fermions, this probability profile also describes the spreading of a local density excitation at infinite temperature, as measured by the normalized connected density-density correlation function~\cite{Lezama2021LogarithmicNoiseInduced}.

We first focus on Gaussian white noise, characterized by zero mean and delta-correlated fluctuations,
\begin{equation}
    \langle\eta(t)\rangle_\eta=0,\qquad
    \langle\eta(t)\eta(t')\rangle_\eta=\gamma\delta(t-t'),
    \label{eq:white_noise}
\end{equation}
where $\gamma$ denotes the noise strength.

Each noise realization $\eta(t)$ generates a unitary evolution of $|\psi(t)\rangle$ under the Hamiltonian in Eq.~\eqref{eq:noisy_hamiltonian}. Noise-averaged quantities can thus be obtained by sampling
noise trajectories, evolving the state for each realization, and averaging over trajectories. We refer to this as the stochastic Hamiltonian approach. For Gaussian white noise, these trajectories provide a unitary unraveling~\cite{Salgado2002,Lezama2021LogarithmicNoiseInduced} 
of the Lindblad dynamics introduced in Sec.~\ref{sec:lindblad_equation}, which
exactly governs the noise-averaged density matrix
$\rho(t)=\langle|\psi(t)\rangle\langle\psi(t)|\rangle_\eta$.

\subsection{Lindblad equation}
\label{sec:lindblad_equation}

For the Gaussian white noise defined in Eq.~\eqref{eq:white_noise}, the noise-averaged density matrix $\rho$ obeys the Lindblad equation~\cite{Chenu2017,Kiely2021ExactClassicalNoise,Alicki2010QuantumOpenSystems},
\begin{equation}
    \frac{d\rho}{dt}=-i[\hat H_0,\rho]
    +\hat L\rho\hat L^{\dagger}
    -\frac{1}{2}\{\hat L^{\dagger}\hat L,\rho\},
    \label{eq:lindblad}
\end{equation}
with a single jump operator at the noisy site,
\begin{equation}
    \hat L=\sqrt{\gamma}\,\hat n_{L/2}.
    \label{eq:dephasing_rate}
\end{equation}
We solve Eq.~\eqref{eq:lindblad} with the initial condition $\rho(0)=\ket{L/2}\bra{L/2}$. 

The probability profile is obtained from the diagonal elements of the noise-averaged density matrix,
\begin{equation}
P(x,t)=\bra{L/2+x}\rho(t)\ket{L/2+x}.
\label{eq:lindblad_profile}
\end{equation}
For the AAH model, we additionally average over independently sampled phases $\phi_c$, unless otherwise specified, whereas no further averaging is required for the Stark model. 
The RMS displacement is then calculated using Eq.~\eqref{eq:rms_displacement}.
 
Although solving the Lindblad equation avoids sampling stochastic trajectories, the vectorized equation involves $L^2$ density-matrix components, compared with $L$ components for each state vector in the stochastic Hamiltonian approach.
We therefore restrict our Lindblad calculations to system sizes of approximately $L=50$, compared with $L=500$ for stochastic Hamiltonian simulations. We minimize finite-size effects by considering sufficiently strong localization and times before significant probability reaches the boundaries. For the colored and non-Gaussian noise processes considered in Sec.~\ref{sec:beyond_white_noise}, we instead use the stochastic Hamiltonian approach, since the white-noise Lindblad equation is generally not exact.

\section{Classical master equation}
\label{sec:classical_master_equation}

We now develop an analytical description of the noise-induced spreading using a classical master equation for the populations of localized eigenstates. After introducing the formalism in Sec.~\ref{sec:analytics_master_equation}, we derive the long-time probability profiles and RMS displacement for the AAH and Stark models in Secs.~\ref{sec:AAH_predictions} and \ref{sec:stark_predictions}.

\subsection{Formalism}
\label{sec:analytics_master_equation}

Noise-induced transitions between eigenstates of $\hat H_0$
can be described by a classical rate equation (Pauli master equation), when energy-basis coherences have little influence on the population dynamics. This approximation is standard in open quantum systems~\cite{BreuerPetruccione2002, Campaioli2024QuantumMaster} and has been used to study bath-induced relaxation in localized systems~\cite{Fischer2016dynamics,WuEtAl2019Thermal, WuEckardt2019Stark,Lezama2021LogarithmicNoiseInduced,Bhakuni2024NoiseInducedAAH,das2026dephasingRelaxation}.

Let $\{\ket{\phi_n}\}$ be the localized eigenstates of the lattice Hamiltonian $\hat H_0$, where $n \in (-L/2,L/2]$ labels the position
of each eigenstate relative to the central site. We denote the eigenstate populations in the CME by $p_n(t)$. They approximate the diagonal density-matrix elements $\bra{\phi_n}\rho(t)\ket{\phi_n}$ and obey
\begin{equation}
    \frac{\partial p_n}{\partial t}
    =\sum_m\left(\Gamma_{nm}p_m
    -\Gamma_{mn}p_n\right),
    \label{eq:master_equation_initial}
\end{equation}
where $\Gamma_{nm}$ is the transition rate from eigenstate $m$ to eigenstate $n$. Keeping only the energy-diagonal part of the density matrix in the Lindblad dissipator gives
\begin{equation}
    \Gamma_{nm}
    =\gamma|\bra{\phi_n}\hat n_{L/2}\ket{\phi_m}|^2
    =\gamma w_n w_m,
    \label{eq:master_rates}
\end{equation}
where
\begin{equation}
    w_n=|\braket{L/2|\phi_n}|^2
    \label{eq:overlap_weights}
\end{equation}
is the weight of eigenstate $n$ on the noisy site and completeness gives $\sum_n w_n=1$. 
Substituting Eq.~\eqref{eq:master_rates} into Eq.~\eqref{eq:master_equation_initial} yields the CME
\begin{equation}
    \begin{aligned}
        \dot p_n(t)&=\gamma w_n\left[B(t)-p_n(t)\right],\\
        B(t)&=\sum_mw_mp_m(t).
    \end{aligned}
    \label{eq:master_equation}
\end{equation}
The coefficient $\gamma w_n$ determines how rapidly the population $p_n(t)$ responds to the weighted mean $B(t)$, defining a characteristic timescale 
\begin{equation}
    \tau_n=\frac{1}{\gamma w_n}.
    \label{eq:characteristic_timescale}
\end{equation}
Eigenstates with smaller weights at the noisy site therefore respond more slowly. 

To obtain the long-time behavior of $p_n(t)$, we first multiply Eq.~\eqref{eq:master_equation} by the integrating factor $e^{\gamma w_nt}$ and integrate both sides:
\begin{multline}
     p_n(t)=p_n(0)e^{-\gamma w_nt}
     +\gamma w_n\int_0^t e^{-\gamma w_n(t-\tau)}B(\tau)\,d\tau.
    \label{eq:integrating_factor}  
\end{multline}
For a particle initially at the noisy site, $\rho(0)=\ket{L/2}\bra{L/2}$ and the initial eigenstate populations are $p_n(0) = |\braket{\phi_n |L/2}|^2 = w_n$.  
At long times, the initial-condition contribution becomes negligible. As justified in Appendix~\ref{app:population_approximation}, the slow variation of $B(t)$ allows us to approximate the integral by replacing $B(\tau)$ with $B(t)$, yielding
\begin{equation}
      p_n(t) \simeq \left( 1 - e^{-\gamma w_n t} \right) B(t).
    \label{eq:main_tilde_p_approx}  
\end{equation}
Normalizing, $\sum_n p_n(t) = 1$, we obtain
\begin{equation}
   p_n(t) \simeq \frac{1 - e^{-\gamma w_n t}}{\sum_m \left( 1 - e^{-\gamma w_m t} \right)}.
   \label{eq:main_p_0_approx}
\end{equation}
Appendix~\ref{app:master_equation} shows that, for the initial condition $p_n(0)=w_n$, this approximation is asymptotically exact within the CME whenever the denominator is slowly varying, a condition satisfied by the weights considered below.

Transforming the energy-diagonal density matrix to the site basis gives the probability profile
\begin{equation}
    P(x,t)=\sum_n|\braket{L/2+x|\phi_n}|^2p_n(t).
    \label{eq:population_projection}
\end{equation}

We now apply these results to the AAH and Stark models in the long-time, infinite-lattice limit.

\subsection{Analytical expressions for the AAH model}
\label{sec:AAH_predictions}

The phase-dependent spatial fluctuations of the AAH
eigenstates [Eq.~\eqref{eq:aah_eigenstate_form}] prevent an exact analytical determination of the weights $w_n$. We therefore approximate the eigenstate probabilities by their exponential envelopes,
\begin{equation}
    |\braket{L/2+x|\phi_n}|^2 \simeq Ce^{-2|x-n|/\xi},
    \label{eq:aah_eigenstate_envelope}
\end{equation}
where $C=\tanh(1/\xi)$ is the normalization constant and $\xi$ is the localization length in Eq.~\eqref{eq:localization_length}.
The noisy-site weights then become
\begin{equation}
    w_n=Ce^{-2|n|/\xi}.
\end{equation}
The CME then gives the leading long-time approximation for the eigenstate populations,
\begin{equation}
    p_n(t)\simeq
    \frac{1-e^{-\gamma Ct e^{-2|n|/\xi}}}
    {\displaystyle\sum_m\left(1-e^{-\gamma Ct e^{-2|m|/\xi}}\right)}.
    \label{eq:aah_asymptotic_populations}
\end{equation}

The numerator of Eq.~\eqref{eq:aah_asymptotic_populations} approaches unity near the center and decays exponentially at large $|n|$, giving
\begin{equation}
    p_n(t) \propto \begin{cases}
        1, &|n| \lesssim \frac{\xi}{2} \log(\gamma C t), \\
        \gamma C t e^{-\frac{2|n|}{\xi}}, &|n| \gtrsim \frac{\xi}{2} \log(\gamma C t).
    \end{cases}
\end{equation}
Here, the crossover $n_* \simeq \frac{\xi}{2} \log(\gamma C t)$ is estimated by setting $\gamma Ct e^{-2 n_*/\xi} \sim 1$. This predicts a plateau width of
\begin{equation}
    b(t) = 2n_* \simeq \xi \log(\gamma C t).
    \label{eq:aah_plateau_width}
\end{equation}

For the exponential AAH weights, Eq.~\eqref{eq:characteristic_timescale} gives the characteristic timescales
\begin{equation}
    \tau_n=\frac{1}{\gamma C}e^{2|n|/\xi}.
    \label{eq:aah_relaxation_time}
\end{equation}

Using Eq.~\eqref{eq:aah_relaxation_time}, the numerator of Eq.~\eqref{eq:aah_asymptotic_populations} can be written as $1-e^{-t/\tau_n}$, showing that $\tau_n$ is the characteristic relaxation timescale on which eigenstate $n$ joins the expanding plateau. For $t\gg\tau_n$, the numerator approaches unity, giving nearly equal populations inside the plateau, whereas for $t\ll\tau_n$, it is approximately $t/\tau_n = \gamma Cte^{-2|n|/\xi}$, describing the exponential tails. The crossover between these regimes occurs at $t\sim\tau_n $. Since $\tau_n$ increases exponentially with the distance $|n|$, eigenstates farther from the noisy site join the plateau at progressively later times, explaining its logarithmic expansion in Eq.~\eqref{eq:aah_plateau_width}.

Projecting Eq.~\eqref{eq:aah_asymptotic_populations} onto the site basis using Eq.~\eqref{eq:population_projection} and taking the second moment yields (see Appendix~\ref{app:rms_spreading})
\begin{equation}
    R(t)=\frac{\xi}{2\sqrt{3}}\log(\gamma Ct)+O(1).
    \label{eq:analytical_rms}
\end{equation}
The leading coefficient can also be understood by approximating the probability profile as a uniform plateau of width $b(t)$ and height $1/b(t)$, neglecting the tails. Taking the square root of the second moment gives $R(t)\simeq b(t)/(2\sqrt{3})$, which, together with Eq.~\eqref{eq:aah_plateau_width}, reproduces the leading coefficient in Eq.~\eqref{eq:analytical_rms}.

\subsection{Analytical expressions for the Stark model}
\label{sec:stark_predictions}

For the Stark model, the infinite-lattice Bessel eigenstates in Eq.~\eqref{eq:stark_eigenstate_form} give the noisy-site weights exactly as
\begin{equation}
    w_n=\mathrm{J}_n\!\left(\frac{2J}{F}\right)^2.
    \label{eq:stark_eigenstate_probabilities}
\end{equation}
The corresponding leading long-time CME populations are
\begin{equation}
    p_n(t)\simeq
    \frac{1-e^{-\gamma t\mathrm{J}_n(2J/F)^2}}
    {\displaystyle\sum_m\left(1-e^{-\gamma t\mathrm{J}_m(2J/F)^2}\right)}.
    \label{eq:stark_asymptotic_populations}
\end{equation}
This exponential-Bessel expression predicts a central plateau with factorial tails. 
Using Eq.~\eqref{eq:bessel_factorial_approx} and Stirling's formula, we estimate the crossover $n_*$ from $\gamma t\mathrm{J}_{n_*}(2J/F)^2\sim 1$ and obtain
\begin{equation}
    n_* \simeq \frac{\log(\gamma t)}
    {2 \operatorname{W}_0\!\left[\dfrac{F}{2eJ}\log(\gamma t)\right]},
    \label{eq:stark_crossover}
\end{equation}
where $\operatorname{W}_0$ is the principal Lambert function, and $e$ is Euler's number. The numerator of Eq.~\eqref{eq:stark_asymptotic_populations} can then be approximated as
\begin{equation}
    p_n(t) \propto \begin{cases}
        1, &|n| \lesssim n_*, \\
        \gamma t \frac{(J/F)^{2|n|}}{(|n|!)^2}, &|n| \gtrsim n_*.
    \end{cases}
    \label{eq:stark_numerator_approx}
\end{equation}

For the Stark weights, Eq.~\eqref{eq:characteristic_timescale} gives the characteristic timescales
\begin{equation}
    \tau_n=\frac{1}{\gamma\,\mathrm{J}_n(2J/F)^2}.
    \label{eq:stark_relaxation_time}
\end{equation}

Analogously, projecting Eq.~\eqref{eq:stark_asymptotic_populations} onto the site basis and taking the second moment yields (see Appendix~\ref{app:rms_spreading})
\begin{equation}
    R(t)=
    \frac{\log(\gamma t)}
    {2\sqrt3\operatorname{W}_0\!\left[\dfrac{F}{2eJ}\log(\gamma t)\right]}+O(1).
    \label{eq:stark_rms_asymptotic}
\end{equation}

Since $\operatorname{W}_0(z)\simeq\log z$ for large $z$, the leading asymptotic behavior is $R(t)\simeq \log(\gamma t)/[2\sqrt{3}\log\log(\gamma t)]$, which grows more slowly than $\log t$. The convergence to this simpler form is very slow, making the Lambert-function expression in Eq.~\eqref{eq:stark_rms_asymptotic} more informative at large finite times. The leading result also follows from the uniform-plateau estimate used above, with $b(t)=2n_*$ from Eq.~\eqref{eq:stark_crossover}.

\begin{figure}[t]
    \centering
    \includegraphics[width=\columnwidth]{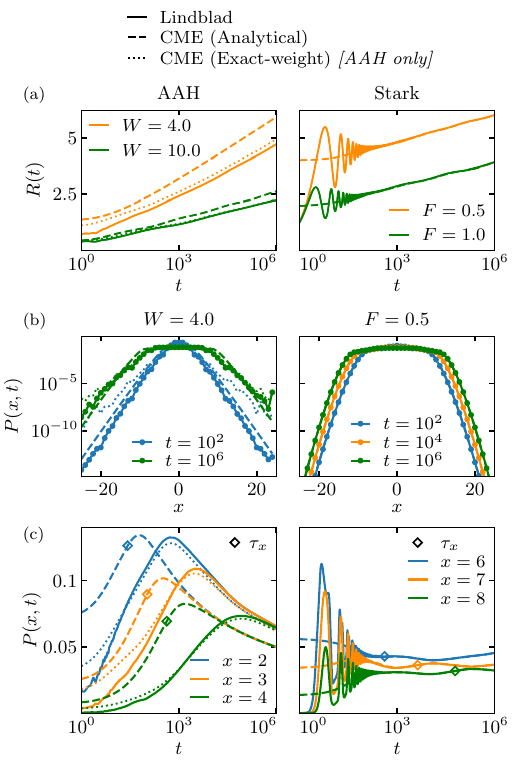}
    \caption{Comparison of numerical results from the
    Lindblad equation (solid) with analytical CME results (dashed) [Sec.~\ref{sec:analytic_model_results}] and exact-weight CME results (dotted, AAH only) [Sec.~\ref{sec:exact_master_results}]. (a) RMS displacement $R(t)$ for AAH with $W=4.0,10.0$ (left) and Stark with $F=0.5,1.0$ (right). (b) Snapshots of the probability profile $P(x,t)$ at various times for AAH with $W=4.0$ (left) and Stark with $F=0.5$ (right). (c) Time evolution of the site probabilities $P(x,t)$ at selected sites for AAH with $W=4.0$ (left) and Stark with $F=0.5$ (right). Open diamonds mark the analytical relaxation times $\tau_x$ [Eqs.~\eqref{eq:aah_relaxation_time},~\eqref{eq:stark_relaxation_time}]. All panels use $L=50$, $J=1$, and white noise with $\gamma=1$; AAH curves are averaged over $10^4$ phase realizations, while Stark curves require no averaging.
    }
    \label{fig:analytic_master}
\end{figure}

\begin{figure*}[t]
    \centering
    \includegraphics[width=\textwidth]{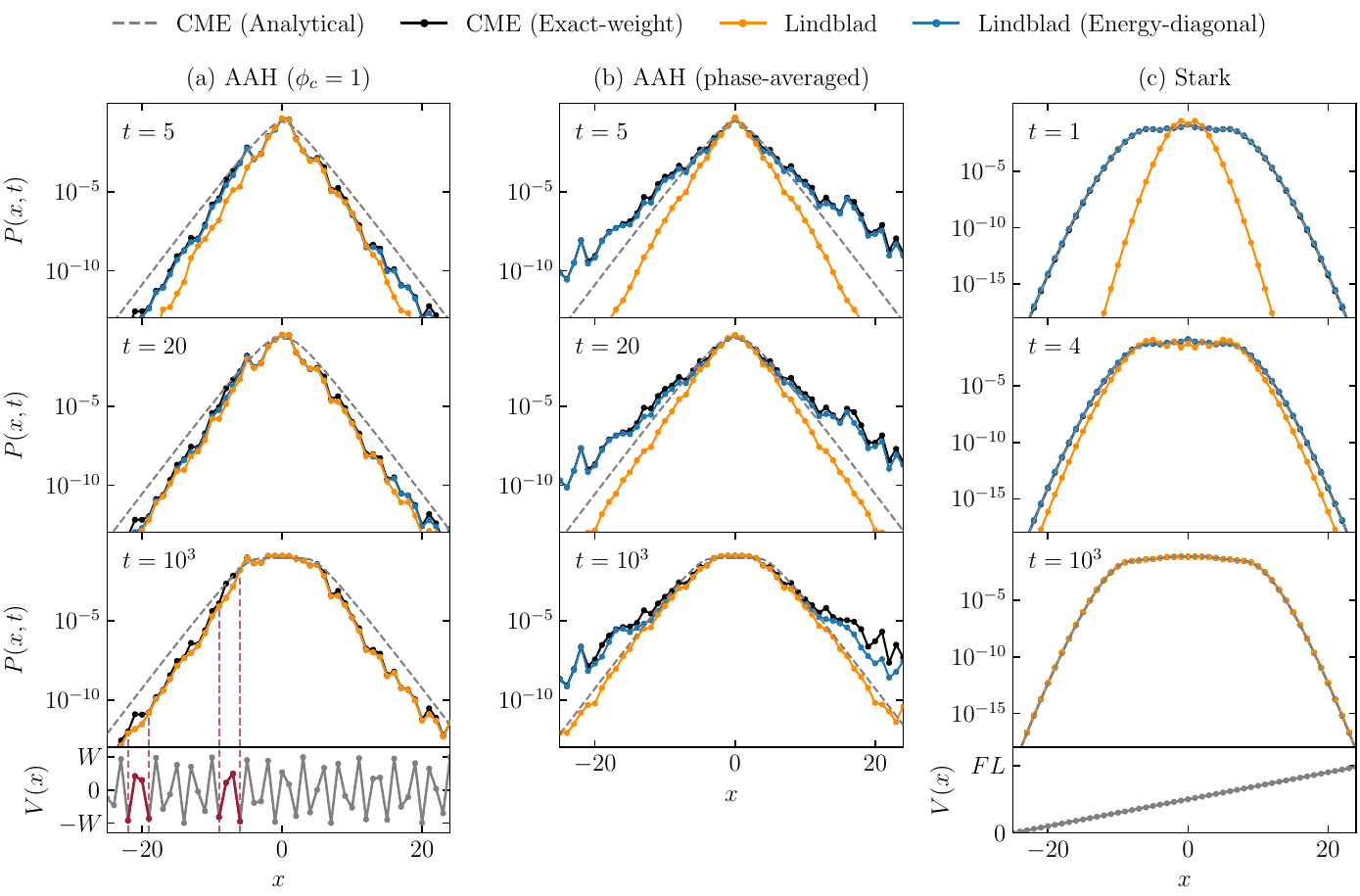}
    \caption{Site-probability snapshots from the analytical CME (gray dashed), exact-weight CME (black), full Lindblad dynamics (orange), and its energy-diagonal projection (blue). (a) AAH at $W=4.0$ and $\phi_c=1$. (b) Phase-averaged AAH at $W=4.0$. Both AAH columns show $t=5,20,10^3$. (c) Stark at $F=0.5$ and $t=1,4,10^3$. Bottom panels in (a,c) show $V(x)=W\cos(2\pi\beta x+1)$ and $V(x)=F(x+L/2)$, respectively; red segments and dashed vertical guides in (a) identify selected local potential regions and their boundaries. All panels use $L=50$ and $J=\gamma=1$, with initial conditions $p_n(0)=w_n$ for the CME and $\ket{L/2}$ for Lindblad dynamics. The energy-diagonal curves remove coherences from the evolved state only at each observation time. In (b), the exact-weight CME and Lindblad results are averaged over $10^4$ phase realizations, with the energy-diagonal projection performed before phase averaging.}
    \label{fig:exact_master}
\end{figure*}

\section{Validity of CME and the role of quantum coherences}
\label{sec:comparison_with_quantum_dynamics}
In this section, we assess the accuracy of the CME predictions and the role of quantum coherences in the spreading dynamics through comparisons with numerical Lindblad results.

\subsection{Comparison with full Lindblad dynamics}
\label{sec:analytic_model_results}

In Fig.~\ref{fig:analytic_master}, we compare the analytical CME predictions for the RMS displacement $R(t)$ and site-probability profile $P(x,t)$ with the Lindblad results.  We calculate these quantities from the approximate CME populations in Eqs.~\eqref{eq:aah_asymptotic_populations} and \eqref{eq:stark_asymptotic_populations}, without using the additional asymptotic approximations leading to Eqs.~\eqref{eq:analytical_rms} and~\eqref{eq:stark_rms_asymptotic}.

For the Stark model, the analytical CME prediction based on exact infinite-lattice Bessel eigenstates is in excellent agreement with the Lindblad results for both $R(t)$ and $P(x,t)$ at long times.  At short times, the Lindblad dynamics exhibits coherent oscillations absent from the CME [Fig.~\ref{fig:analytic_master}(a)]. As dephasing suppresses these oscillations, the agreement improves.

For the AAH model, the analytical CME overestimates the growth of $R(t)$ [Fig.~\ref{fig:analytic_master}(a)], consistent with its prediction of a broader plateau in $P(x,t)$ [Fig.~\ref{fig:analytic_master}(b)]. This discrepancy can arise from both approximating the AAH eigenstates by their exponential envelopes [Eq.~\eqref{eq:aah_eigenstate_envelope}] and neglecting energy-basis coherences in the CME. The agreement improves at $W=10$, where the more strongly localized eigenstates are better approximated by a single exponential envelope.

Figure~\ref{fig:analytic_master}(c) shows the time evolution of the probability at selected fixed sites. For the AAH model, the probability initially increases as the expanding plateau reaches a given site, and subsequently decreases as it is redistributed over an increasing number of sites. For the Stark model, pronounced coherent oscillations at short times are followed by a much slower decrease of the site probabilities that is not visible at the times shown. The open diamonds indicate the characteristic timescales $\tau_x$ [Eqs.~\eqref{eq:aah_relaxation_time} and~\eqref{eq:stark_relaxation_time}] of the eigenstates centered at the corresponding sites. On a finite chain with no eigenstates decoupled from the noise, the site probabilities ultimately approach $1/L$ in the long-time limit.

\subsection{Exponential-envelope approximation vs.\\Exact weights}
\label{sec:exact_master_results}

To assess the effect of the exponential-envelope approximation, we calculate the AAH eigenstate weights $w_n$ [Eq.~\eqref{eq:overlap_weights}] using exact eigenstates for each phase $\phi_c$. We then solve the CME [Eq.~\eqref{eq:master_equation}] with $p_n(0)=w_n$, reconstruct the site probabilities using the same eigenstates [Eq.~\eqref{eq:population_projection}], and average over phases. We refer to this approach as the exact-weight CME. For the Stark model, the infinite-lattice Bessel eigenstates already provide exact weights, so no corresponding envelope approximation is required.

The dotted curves in Figs.~\ref{fig:analytic_master}(a) and~\ref{fig:analytic_master}(c) show that the exact-weight CME substantially improves the agreement with the Lindblad results, although a small overestimate of $R(t)$ remains. This improvement is less apparent in the phase-averaged profiles [Fig.~\ref{fig:analytic_master}(b)]. For a fixed phase, the remaining discrepancies are concentrated at specific sites, but their locations vary with $\phi_c$, so phase averaging distributes them across the profile. This distinction is illustrated in Fig.~\ref{fig:exact_master}. The exact-weight CME, however, still neglects energy-basis coherences.

\begin{figure*}[t]
\centering
\includegraphics[width=\textwidth]{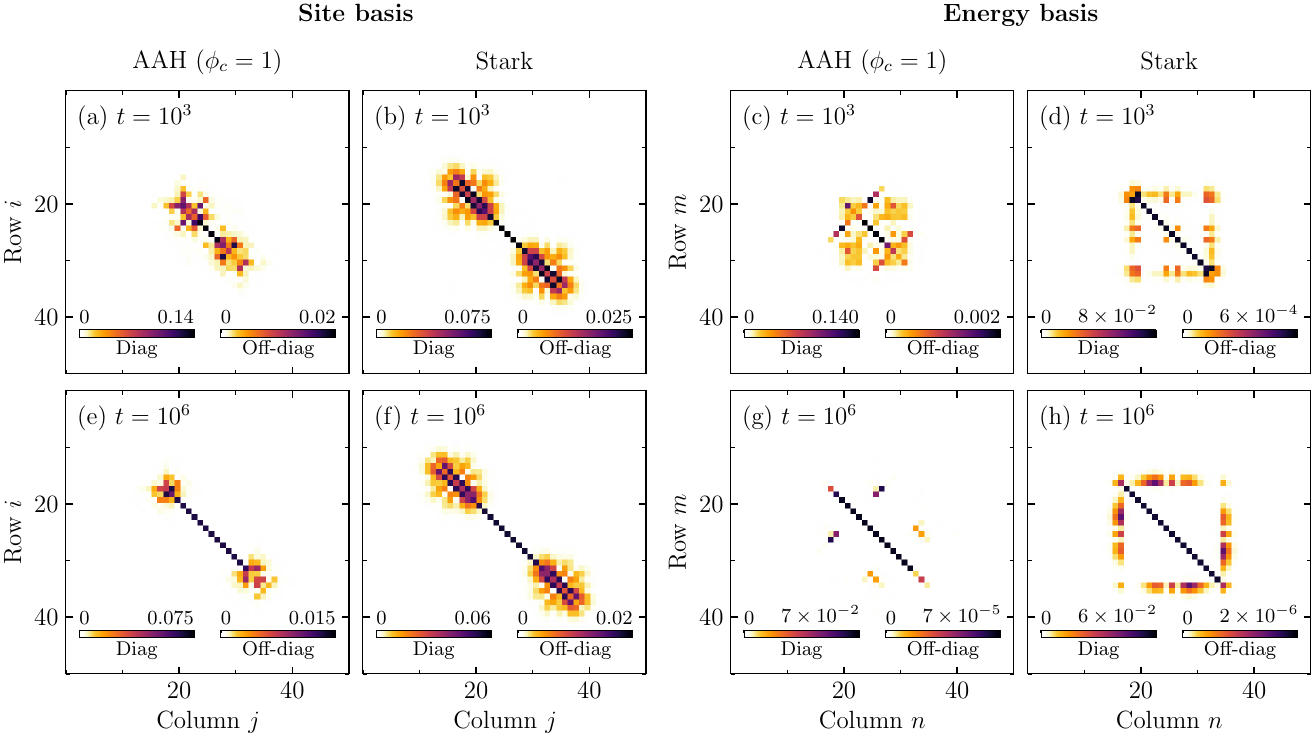}
\caption{Magnitudes of density-matrix elements at $t=10^3$ (top) and $10^6$ (bottom). The first two columns show the results for the AAH model ($W=4.0$, $\phi_c=1$) and the Stark model ($F=0.5$), respectively, in the site basis. The last two columns show the same density matrices in the energy eigenbasis, 
obtained via the transformation $\rho^{(E)}=U_E^\dagger\rho U_E$, where $(U_E)_{in}=\langle i|\phi_n\rangle$, before taking elementwise magnitudes.
For both models, the energy eigenstates are ordered by increasing mean site position. The site-basis axes label lattice sites, while the energy-eigenbasis axes label the ordered eigenstates. Each panel uses separate linear color scales for diagonal and off-diagonal elements, as indicated by the inset colorbars.
In the energy basis, the diagonal and off-diagonal elements represent eigenstate populations and coherences, respectively. All panels use $L=50$ and $J=\gamma=1$, starting from $\ket{L/2}$.}
    \label{fig:lindblad_density_matrix}
\end{figure*}

\subsection{Coherence effects on profiles and populations}
\label{sec:coherence_profile_comparison}

To distinguish the direct contributions of coherences to the site probabilities from their effects on eigenstate populations, we compare the exact-weight CME profile with the full Lindblad profile and its energy-diagonal projection. At each observation time, we obtain the eigenstate populations $p_n^{\mathrm L}(t)=\bra{\phi_n}\rho(t)\ket{\phi_n}$ from the density matrix evolved under the Lindblad equation. We then reconstruct the site probabilities using Eq.~\eqref{eq:population_projection}, replacing the CME populations $p_n(t)$ with $p_n^{\mathrm L}(t)$. 
The projection removes energy-basis interference only at the observation time, while retaining its effects on the preceding population dynamics. Comparing the full and projected Lindblad profiles therefore isolates the direct interference contribution to site probabilities, whereas comparing the projected profile with the exact-weight CME reveals differences
in population dynamics.

Panels (a) and (b) of Fig.~\ref{fig:exact_master} show the AAH profiles at $\phi_c=1$ and after phase averaging, respectively. 
At early times, the exact-weight CME remains closer to the projected Lindblad profile than to the full profile, particularly in the tails. As time increases, the full and projected Lindblad profiles approach one another first near the noisy site and then over a wider region. This behavior is expected, as local dephasing progressively suppresses interference between energy eigenstates. Localized states with smaller overlaps at the noisy site are less strongly affected by the noise, allowing interference contributions to persist longer in the tails.

At $t=10^3$, the exact-weight CME still differs from the projected Lindblad profile at specific AAH sites. Since both profiles are reconstructed from energy-basis populations, these differences cannot be attributed to interference at the observation time. 
Instead, they indicate that coherences have influenced the preceding population dynamics, with effects that can persist even after their direct interference contribution to site probabilities becomes small. These residual discrepancies occur near regions with similar local potentials, highlighted in red in Fig.~\ref{fig:exact_master}(a), suggesting a  role for nearly degenerate localized states, as discussed in Sec.~\ref{sec:coherences_densitymatrix}.

The Stark results in Fig.~\ref{fig:exact_master}(c) provide a contrasting comparison. The exact-weight CME and projected Lindblad profiles agree closely at all displayed times. Both initially differ from the full Lindblad profile because of interference between energy eigenstates, but by $t=10^3$, all three profiles coincide over the populated region.

\subsection{Density-matrix structure and residual coherences}
\label{sec:coherences_densitymatrix}

Figure~\ref{fig:lindblad_density_matrix} shows the density matrix obtained from the Lindblad evolution in the site and energy bases at $t=10^3$ and $10^6$. In both models, the energy-basis off-diagonal elements decrease substantially between these times, consistent with progressive dephasing. In the site basis, the populated central region expands and develops nearly uniform diagonal probabilities, while off-diagonal elements remain most visible near its edges. 
Even when the Lindblad density matrix is diagonal in the energy basis, it can have nonzero off-diagonal elements in the site basis,
\begin{equation}
    \rho^{\mathrm{diag}}_{ij}(t)
    =\sum_n p_n^{\mathrm L}(t)\,\phi_n(i)\phi_n^*(j),
    \label{eq:energy_diagonal_site_elements}
\end{equation}
where $\phi_n(i)=\braket{i|\phi_n}$. Within the central plateau, the localized eigenstates contributing appreciably have approximately equal populations, so their off-diagonal contributions largely cancel by completeness. This cancellation becomes less effective near the plateau edges, where populations remain nonuniform, allowing site-basis off-diagonal elements to persist even when energy-basis coherences are small. 

In the CME picture, the nonuniform populations near the plateau edges reflect the slower relaxation of eigenstates that overlap weakly with the noisy site. Their characteristic relaxation timescales $\tau_n$ are comparable to $t$ [Eq.~\eqref{eq:characteristic_timescale}], so their populations are still approaching the plateau value.

\begin{figure}[t]
    \centering
    \includegraphics[width=\columnwidth]{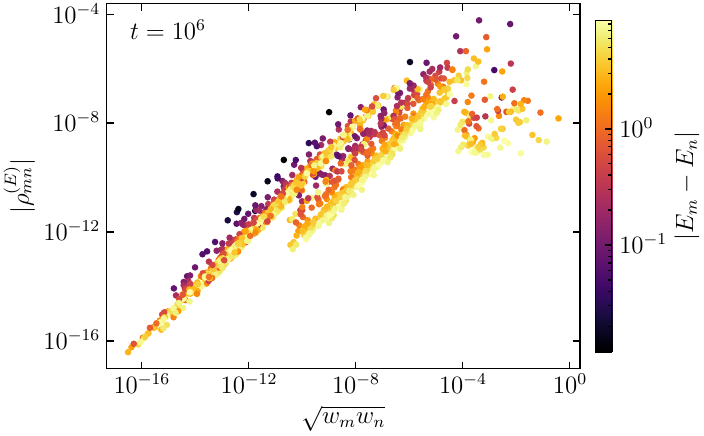}
    \caption{AAH energy-basis coherence magnitude $|\rho^{(E)}_{mn}|$ against the pair weight $\sqrt{w_mw_n}$ at $t=10^6$. Each point represents one off-diagonal pair $m<n$; color shows the energy gap $|E_m-E_n|$ on a logarithmic scale. Both axes are logarithmic. Parameters and initial state match the fixed-phase AAH panels of Fig.~\ref{fig:lindblad_density_matrix}: $L=50$, $W=4.0$, $\phi_c=1$, $J=\gamma=1$, starting from $\ket{L/2}$, with no phase averaging.}
    \label{fig:energy_coherences_weights}
\end{figure}

At $t=10^6$, the largest residual energy-basis coherences in the AAH model are concentrated in a few eigenstate pairs [Fig.~\ref{fig:lindblad_density_matrix}(g)], whereas the much weaker Stark coherences predominantly involve eigenstates near the edges of the populated region [Fig.~\ref{fig:lindblad_density_matrix}(h)]. To investigate the possible role of nearly degenerate states in the surviving AAH coherences, we plot their magnitudes at $t=10^6$ and $\phi_c=1$ against $\sqrt{w_mw_n}$ in Fig.~\ref{fig:energy_coherences_weights}, with colors indicating the energy splittings $|E_m-E_n|$. The quantity $\sqrt{w_mw_n}$ quantifies the coupling between eigenstates through the local-noise operator, since $|\bra{\phi_m}\hat n_{L/2}\ket{\phi_n}|=\sqrt{w_mw_n}$. For the initially localized state $\rho(0)=\ket{L/2}\bra{L/2}$, it also equals the magnitude of the initial energy-basis coherence, $|\bra{\phi_m}\rho(0)\ket{\phi_n}|=\sqrt{w_mw_n}$.

For pairs with comparable coupling to the noise, some of the larger residual coherences occur between states with small energy splittings. Their relative phases evolve slowly, making secular averaging less effective~\cite{trushechkin2021unifiedGKLS,gerry2024multipleTimescales}. However, nearly degenerate states that couple weakly to the noise may have little influence on population transfer. The residual coherence magnitudes also depend on the ongoing population dynamics. 

The Stark eigenenergies, in contrast, are approximately equally spaced by $|F|$. The AAH model can instead contain nearly degenerate eigenstates.
This spectral difference  explains the weaker influence of coherences on the population dynamics in the Stark model, consistent with the excellent agreement between the exact-weight CME and energy-diagonal Lindblad profiles in Fig.~\ref{fig:exact_master}(c).

Overall, these results show that the CME captures the main features of noise-induced spreading in both models, while residual coherence effects can produce differences in the detailed AAH probability profiles.

\begin{figure*}[t]
    \centering
    \includegraphics[width=\textwidth]{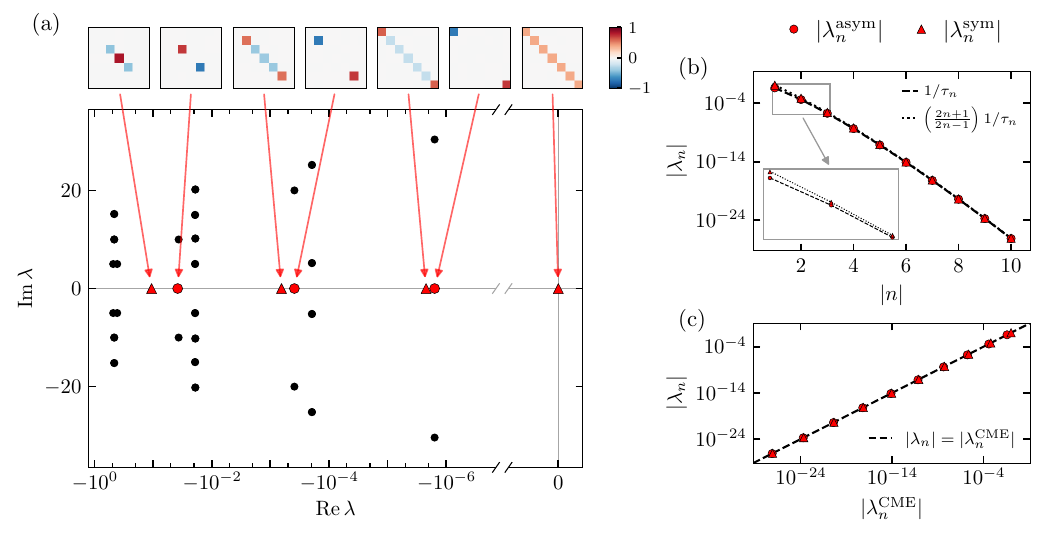}
    \caption{Stark Lindbladian spectrum and comparison with the CME.  (a) Lindbladian spectrum and representative eigenmatrices in the energy basis for an open Stark chain of $L=7$ sites with noise at the central site. Black points denote complex eigenvalues, while red circles and triangles denote real eigenvalues of antisymmetric and symmetric modes, respectively; the triangle at $\lambda=0$ corresponds to the steady state. Arrows connect selected eigenvalues to heatmaps of $\operatorname{Re}[(R_a)_{nm}]$, normalized to unit Frobenius norm, with eigenstates ordered by increasing energy. (b) Magnitudes of the antisymmetric (circles) and symmetric (triangles) real Lindbladian eigenvalues versus the distance $|n|$ of the associated eigenstate pair from the noisy site, compared with the exact antisymmetric CME rate [Eq.~\eqref{eq:stark_antisymmetric_rate}, dashed line] and the approximate symmetric rate [Eq.~\eqref{eq:stark_symmetric_rate}, dotted line]. (c) Magnitudes of the real Lindbladian eigenvalues versus those of the CME generator $M$, both ordered by increasing magnitude, with markers as in (b); the dashed line indicates equality. Panels (b) and (c) use $L=51$ and show the 20 nonzero real eigenvalues with $1\le|n|\le 10$; the Lindbladian eigenvalues were computed by Arnoldi iteration with 110-digit working precision, needed to resolve rates spanning more than 25 orders of magnitude. All panels use $F=5$ and $J=\gamma=1$, with noise at the central site $c=(L+1)/2$.}
    \label{fig:lindbladian_spectrum_modes}
\label{fig:lindbladian_stark_relaxation_rates}
\end{figure*}

\section{Lindbladian spectra}
\label{sec:lindbladian_spectra}

The spectrum of the Lindbladian provides a complementary characterization of the noise-averaged dynamics. Relaxation in dissipative systems is often summarized by a single timescale, the inverse of the Lindbladian gap. In contrast, here the combination of localized eigenstates and local dissipation produces a broad hierarchy of relaxation rates, reflected in real nonzero Lindbladian eigenvalues whose absolute values span many orders of magnitude. This hierarchy originates from the spatial decay of the eigenstate weights $w_n$ at the noisy site. As we show below, the eigenmatrices corresponding to nonoscillatory relaxation modes are predominantly diagonal in the energy basis, with dominant contributions associated with a few localized Hamiltonian eigenstates. Since each of these eigenstates is localized around a particular site, this allows a direct spatial interpretation of the Lindbladian eigenmatrices: each of these relaxation modes can be associated with a distance $|n|$ from the noisy site.  The corresponding eigenvalue has magnitude of order $\gamma w_n$, the inverse of the characteristic timescale $\tau_n$ [Eq.~\eqref{eq:characteristic_timescale}] on which the eigenstates localized at distance $|n|$ join the expanding plateau (Sec.~\ref{sec:classical_master_equation}). 

This correspondence ties the structure of the Lindbladian spectrum directly to the ultraslow spreading. For exponentially localized eigenstates, successive relaxation rates (and hence magnitudes of successive real Lindbladian eigenvalues) decrease by a roughly constant factor $e^{-2/\xi}$ per site, so the eigenvalues are approximately evenly spaced on a logarithmic scale.   For Wannier-Stark eigenstates, the magnitudes decrease factorially, so their spacing on a logarithmic scale widens with $|n|$.  The time for the plateau to reach distance $|n|$ is of the order of the inverse magnitude of the corresponding eigenvalue. Evenly spaced eigenvalues on a logarithmic scale therefore imply a plateau that grows as $\log t$, while the widening spacing for the Stark model reflects the sublogarithmic spreading.  

In the remainder of this section, we make this picture quantitative for the Stark model, for which the reflection symmetry of the eigenstate weights at the noisy site, $w_{-n} = w_n$, permits an analytical treatment within the CME.
Writing Eq.~\eqref{eq:lindblad} as $\dot\rho=\mathcal L(\rho)$, the right Lindbladian eigenmatrices are defined as
\begin{equation}
    \mathcal L(R_a)=\lambda_a R_a,
    \qquad \lambda_a=-\kappa_a+i\omega_a,
    \label{eq:lindbladian_modes}
\end{equation}
where $\kappa_a$ and $\omega_a$ are the decay rate and oscillation frequency, respectively. The corresponding relaxation times are
\begin{equation}
    \tau_a^{\mathcal L} = \frac{1}{\kappa_a} 
    =\frac{1}{-\operatorname{Re}\lambda_a},
    \qquad \kappa_a>0.
    \label{eq:lindbladian_relaxation_time}
\end{equation}
We focus on the nonzero real eigenvalues, describing nonoscillatory relaxation modes.  We compute the full Lindbladian spectrum for $L=7$ and use high-precision Arnoldi iteration to obtain selected eigenvalues for $L=51$. 

Figure~\ref{fig:lindbladian_spectrum_modes}(a) shows the Lindbladian spectrum and representative eigenmatrices for an $L=7$ Stark chain.  The zero eigenvalue corresponds to the stationary state $\rho_{\mathrm{ss}}=I/L$, with uniform site probabilities $P_i^{\mathrm{ss}}=1/L$. The modes with nonzero real eigenvalues are predominantly diagonal in the energy basis and exhibit two characteristic population patterns. The antisymmetric modes have diagonal elements of opposite signs for eigenstates centered at $\pm n$ relative to the noisy site, whereas the symmetric modes have diagonal elements of the same sign for these pairs, compensated by opposite signs on other eigenstates. Since the Lindbladian preserves the trace, $\operatorname{Tr}R_a=0$ for $\lambda_a\neq0$, so the diagonal elements of each nonstationary mode sum to zero.

The CME provides a simple explanation for these patterns. The paired Stark eigenstates have equal weights at the noisy site, $w_{-n}=w_n$, both on the infinite lattice and on the odd, centered finite chains considered here.
Subtracting their population equations in Eq.~\eqref{eq:master_equation} cancels the common term $B(t)$ and gives
\begin{equation}
    q_n=p_n-p_{-n},
    \qquad \dot q_n=-\gamma w_n q_n.
    \label{eq:stark_antisymmetric_population}
\end{equation}
Each antisymmetric population difference therefore evolves independently, with CME eigenvalue
\begin{equation}
    \lambda_n^{\mathrm{asym,CME}}
    =-\gamma w_n=-\frac{1}{\tau_n}.
    \label{eq:stark_antisymmetric_rate}
\end{equation}

Thus, for these antisymmetric CME modes, the characteristic timescales $\tau_n$ introduced in Sec.~\ref{sec:classical_master_equation} are exact relaxation times.

The symmetric modes, in contrast, remain coupled through $B(t)$. Adding the CME equations for the paired eigenstates gives
\begin{equation}
    s_n=p_n+p_{-n},
    \qquad
    \dot s_n=-\gamma w_n s_n+2\gamma w_n B(t).
    \label{eq:stark_symmetric_population}
\end{equation}
For rapidly decreasing Stark weights, we can estimate the symmetric decay rates analytically from this equation.
For a symmetric mode associated with the eigenstates localized at $\pm n$ ($n\ge1$), we assume that the $2n-1$ eigenstates between them respond much faster, owing to their larger weights at the noisy site, and that more distant eigenstates contribute negligibly. The CME then
gives
\begin{equation}
\lambda_n^{\mathrm{sym,CME}}
\simeq-\gamma w_n\frac{2n+1}{2n-1}.
\label{eq:stark_symmetric_rate}
\end{equation}

The derivation is given in Appendix~\ref{app:stark_symmetric_rates}. Figure~\ref{fig:lindbladian_stark_relaxation_rates}(b) compares the antisymmetric and symmetric Lindbladian decay rates with the exact and approximate CME predictions, respectively.  
Both predictions match the Lindbladian rates.
As expected, the symmetric modes relax faster than their antisymmetric counterparts, with the relative difference decreasing at larger distances from the noisy site, consistent with the factor $(2n+1)/(2n-1)$, particularly in the strongly localized regime considered.

For the centered initial condition $p_n(0)=w_n=w_{-n}$, the antisymmetric population differences vanish, $q_n(0)=0$. Since they evolve independently according to Eq.~\eqref{eq:stark_antisymmetric_population}, these modes remain unexcited throughout the CME evolution, despite having nonzero decay rates. The spreading dynamics therefore involves only symmetric population modes, whose relaxation rates are approximately given by Eq.~\eqref{eq:stark_symmetric_rate}, linking them to the characteristic timescales $\tau_n$ governing the expansion of the central probability plateau.

Finally, in Fig.~\ref{fig:lindbladian_stark_relaxation_rates}(c), we compare the relaxation spectra of the Lindbladian and the CME generator. Writing the CME as $\dot{\mathbf{p}}=M\mathbf{p}$, with $M_{nm}=\gamma(w_nw_m-w_n\delta_{nm})$, we compare the 20 nonzero real Lindbladian eigenvalues associated with distances $n=1,\ldots,10$ with the corresponding eigenvalues of $M$, ordering both sets by increasing magnitude. Their close agreement indicates that the CME accurately captures the nonoscillatory Lindbladian relaxation rates for the parameters studied.

A similar correspondence between the CME and Lindbladian relaxation rates is also observed for the AAH model (not shown), although its phase-dependent eigenstate weights generally lack the reflection symmetry that permits the analytical treatment developed here for the Stark model.
The Lindbladian gap and spectrum have also been analyzed in previous studies of localized chains with boundary dissipation~\cite{zhou2022liouvillianGap,berger2025localLindbladBath, AlbertHaqueDutta_arXiV2026_MpembaStark}.

\section{Colored noise and propagator dynamics}
\label{sec:beyond_white_noise}

In Secs.~\ref{sec:classical_master_equation}--\ref{sec:lindbladian_spectra}, we focused on Gaussian white noise. We now investigate how the spreading dynamics depends on the distribution of the noise values and on their temporal correlations by considering non-Gaussian and colored noise.  In Fig.~\ref{fig:system_noise_types}, we showed numerically for several types of noise that the phenomena discussed in this work --- the plateau structure of the probability profile and its ultraslow spreading --- are robust and do not require finely tuned forms of noise.  

Below, we define the different noise types used in  Fig.~\ref{fig:system_noise_types} (Sec.~\ref{sec:defining_different_noise_types}) and study the effect of varying the temporal correlations present in the noise (Sec.~\ref{sec:noise_comparison}).  We focus on piecewise-constant noise, for which it is natural to consider the time evolution in discrete steps, with each step described by a unitary propagator. Snapshots of the accumulated unitary propagator provide an alternative and instructive visualization of the spreading process (Sec.~\ref{sec:unitary_chain}).

The white-noise Lindblad equation is generally no longer exact for the alternative noise processes considered in this section.  We therefore use the stochastic Hamiltonian in Eq.~\eqref{eq:noisy_hamiltonian} to calculate the noise-averaged dynamics. In this section, we focus on the AAH model, but similar behavior is observed in the Stark model (not shown).

\subsection{Different noise types}
\label{sec:defining_different_noise_types}

We consider piecewise-constant noise, where the fluctuating potential $\eta(t)$ at the noisy site is held constant over intervals of duration $T$. During the $k\text{-th}$ interval, with $k\in\mathbb Z$, we set
\begin{equation}
    \eta(t) = V_0 \eta_k,\qquad kT\leq t<(k+1)T.
    \label{eq:piecewise_noise}
\end{equation}
Here, $\eta_k$ is the random variable specifying the potential during the $k\text{-th}$ interval, and $V_0$ is the noise amplitude. Since the Hamiltonian is constant within each interval, the corresponding time evolution can be calculated using a single unitary propagator.

For independent noise values $\eta_k$ with zero mean and unit variance, the two-time correlation $\langle\eta(t)\eta(t')\rangle_\eta$ equals $V_0^2$ when $t$ and $t'$ belong to the same update interval and vanishes otherwise. Averaging over the time origin gives an autocorrelation function that depends only on the time difference $\Delta t=t'-t$,
\begin{equation}
\begin{aligned}
C_T(\Delta t)
&=\lim_{\mathcal T\to\infty}\frac{1}{\mathcal T}
\int_0^{\mathcal T}
\langle\eta(t)\eta(t+\Delta t)\rangle_\eta\,dt\\
&=
\begin{cases}
V_0^2\left(1-\dfrac{|\Delta t|}{T}\right),
&|\Delta t|\leq T, \\
0,&|\Delta t|>T.
\end{cases}
\end{aligned}
\label{eq:eta_temporal_correlations}
\end{equation}

We consider five choices for the sequence $\{\eta_k\}$, each with zero mean and unit variance. For Gaussian, uniform, and binary noise, the values $\eta_k$ are sampled independently from $\mathcal N(0,1)$, $\mathcal U[-\sqrt{3},\sqrt{3}]$, and the equiprobable values $\eta_k=\pm1$, respectively. We also consider two experimentally relevant noise processes~\cite{Onac2006,Krzywda2020}. The first is $1/f$ noise, generated by Fourier filtering a Gaussian sequence so that its power spectrum scales as $1/f$ above a low-frequency cutoff $f_{\min}=10^{-6}$ and vanishes below this cutoff. Unlike the independent noise processes, the resulting sequence has temporal correlations between different intervals. The second models shot-noise-like fluctuations $\eta_k=s_kN_k/\sqrt{\lambda+\lambda^2}$, where $N_k\sim\mathrm{Poisson}(\lambda)$, $\lambda=0.01$, and $s_k=\pm1$ are independent equiprobable signs. Here, $\lambda$ is the mean Poisson count per interval. Figure~\ref{fig:system_noise_types} shows that all five noise processes produce qualitatively similar ultraslow spreading and a nearly flat central probability plateau over the simulated time range.

\subsection{Comparison of piecewise-constant noise with white noise}
\label{sec:noise_comparison}

\begin{figure}[t]
    \centering
    \includegraphics[width=\columnwidth]{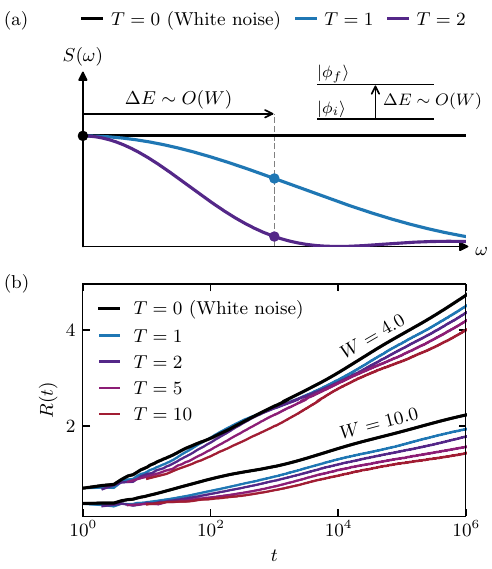}
    \caption{Properties of colored noise, under a piecewise-constant model that varies over intervals of duration $T$. (a) Schematic of noise spectrum $S(\omega)$ from Eq.~\eqref{eq:noise_spectrum} for $T=0$ (white noise) and $T=1,2$ (colored noise), at a fixed noise strength $\gamma$. Noise-induced transitions probe the spectrum at the energy differences $\Delta E$ between eigenstates, whose characteristic range depends on $W$.
    (b) Comparison of RMS displacement $R(t)$ for white noise (black) and colored noise with $T=1,2,5,10$ (colored), for the AAH model with $W=4.0$ and $10.0$. White-noise curves are obtained from the Lindblad equation, averaged over $10^4$ phases, and colored-noise curves from the stochastic Hamiltonian, averaged over $5\times10^4$ phase and noise realizations. All panels use $L=50$ and $J=\gamma=1$.}
    \label{fig:noise_spectrum}
\end{figure}

For independently sampled Gaussian noise, the white-noise limit is obtained by taking $T\to0$ while keeping $V_0^2T$ fixed. The triangular correlation function in Eq.~\eqref{eq:eta_temporal_correlations} has width $2T$ and area $V_0^2T$. As $T$ approaches zero, it therefore converges to a delta function,
\begin{equation}
    C_T(\Delta t)
    \xrightarrow{T\to 0}
     V_0^2T\,\delta(\Delta t).
    \label{eq:white_noise_limit}
\end{equation}
The corresponding white-noise strength is therefore identified by comparison to Eq.~\eqref{eq:white_noise},
\begin{equation}
    \gamma=V_0^2T.
    \label{eq:def_noise_strength}
\end{equation}
Thus, the white-noise limit requires increasing the noise amplitude as $T$ decreases. At fixed $V_0$, the integrated noise strength would instead vanish.

For independently sampled, piecewise-constant noise, the power
spectrum is the Fourier transform of the autocorrelation function
in Eq.~\eqref{eq:eta_temporal_correlations}:
\begin{equation}
\begin{aligned}
S(\omega)
&=\int_{-\infty}^{\infty}
C_T(\Delta t)e^{i\omega\Delta t}\,d\Delta t=\gamma
\left[\frac{\sin(\omega T/2)}{\omega T/2}\right]^2.
\end{aligned}
\label{eq:noise_spectrum}
\end{equation}

Figure~\ref{fig:noise_spectrum}(a) illustrates the power spectrum
for different values of $T$ at fixed $\gamma$. White noise has
a flat spectrum, $S(\omega)=\gamma$, whereas finite $T$ produces
a sinc-squared spectrum whose central peak narrows as $T$
increases. Increasing $T$ can therefore suppress transitions
between localized eigenstates and slow the spreading.

Figure~\ref{fig:noise_spectrum}(b) shows that increasing $T$ slows the growth of the RMS displacement, with a more pronounced effect at larger $W$. Here, $\gamma=V_0^2T$ is kept fixed by choosing $V_0=\sqrt{\gamma/T}$. The stronger suppression at larger $W$ is consistent with the broader range of energy differences between eigenstates, causing more transitions to probe frequencies where the noise spectrum has reduced power.  Studies of AAH chains coupled to non-Markovian quantum baths have also shown that memory effects influence transport, primarily modifying the dynamical timescales in the localized regime~\cite{suarez2026phaseDependent}.

\subsection{Sequence of unitary propagators}
\label{sec:unitary_chain}

For piecewise-constant noise, the time evolution is naturally expressed as a sequence of unitary propagators. Here, rather than following the evolution of a particular initial state, we analyze the statistical properties of the full accumulated propagator. Its matrix-element statistics characterize spreading between different lattice sites, while its eigenphase statistics probe the emergence of random-matrix correlations.

For Gaussian noise $\eta_k\sim\mathcal N(0,1)$, the Hamiltonian during the $k\text{-th}$ interval is $\hat H^{(k)}=\hat H_0+V_0\eta_k\hat n_{L/2}$. After $N$ intervals, the accumulated unitary propagator is
\begin{equation}
U(NT)=e^{-i\hat H^{(N-1)}T}
e^{-i\hat H^{(N-2)}T}\cdots
e^{-i\hat H^{(0)}T}.
    \label{eq:accumulated_unitary}
\end{equation}
Because both the AAH phases $\phi_c$ and the noise trajectories $\{\eta_k\}$ are random, the matrix elements $U_{ij}(t)$ are complex random variables. At short times, $U(t)$ is dominated by its diagonal elements. At sufficiently long times, we observe numerically that the real and imaginary parts of its matrix elements have approximately zero means and approximately equal standard deviations $\sigma_{ij}(t)$,
\begin{equation}
    \begin{split}
        \braket{\text{Re}\,U_{ij}(t)} &\approx\braket{\text{Im}\,U_{ij}(t)} \approx 0, \\
        \text{Var}[\text{Re}\,U_{ij}(t)] &\approx \text{Var}[\text{Im}\,U_{ij}(t)] \approx \sigma^2_{ij}(t).
    \end{split}
\end{equation}
For a particle initially localized at site $j$, the evolved wavefunction amplitudes are $\langle i|\psi(t)\rangle=U_{ij}(t)$. Thus, each column $j$ of $U(t)$ describes the evolution from a different initial site.
The corresponding noise- and phase-averaged probability profile is
\begin{equation}
\begin{aligned}
P(x,t|x_0) =\langle |U_{ij}(t)|^2\rangle \approx 2\sigma_{ij}^2(t),
\end{aligned}
\label{eq:unitary_probability}
\end{equation}
where $x=i-L/2$ and $x_0=j-L/2$ denote the final and initial displacements from the noisy site, respectively.

\begin{figure}[t]
    \centering
    \includegraphics[width=\columnwidth]{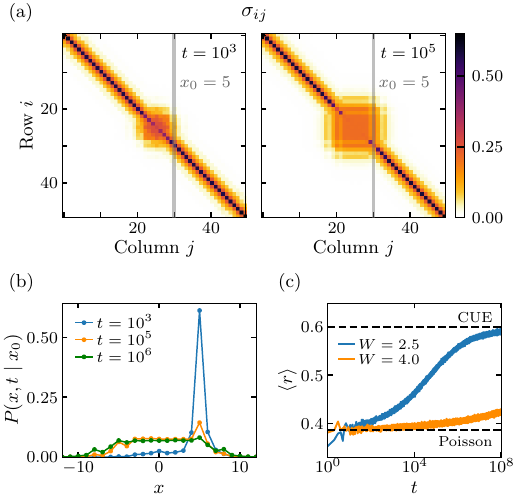}
    \caption{Accumulated unitary propagator and spreading from an off-center initial position in the AAH model. (a) Real-part standard deviations $\sigma_{ij}(t)$ of the propagator elements at $t=10^3$ and $10^5$, showing an approximately square-shaped region that expands ultraslowly around the noisy site $(i,j)=(25,25)$. At the times shown, all elements including the diagonals have approximately zero mean. The shaded column corresponds to the initial position $x_0=5$ used in panel (b). (b) Ensemble-averaged probability profiles $P(x,t|x_0)$ for a particle initially at $x_0=5$, at $t=10^3,10^5,10^6$. A nearly flat plateau develops around the noisy site $x=0$, while the initial peak at $x_0=5$ decreases. (c) Mean phase-spacing ratio $\braket{r}$ for $W=2.5$ and $4.0$, indicating a crossover from Poisson to CUE statistics for $W=2.5$. For $W=4.0$, stronger localization substantially slows this crossover, suggesting that much longer times are required to reach CUE statistics. All panels use $L=50$ and $V_0=T=1$, with $W=4.0$ in (a,b); results are averaged over (a) $5\times10^4$, (b) $2.5\times10^3$, and (c) $500$ phase and noise realizations.
    }
    \label{fig:unitary_widths}
    \label{fig:unitary_offcenter}
\end{figure}

Figure~\ref{fig:unitary_widths}(a) shows the evolving structure of the propagator fluctuations. At short times, appreciable fluctuations are largely concentrated near the diagonal, consistent with localized motion away from the noisy site. As time passes, an approximately uniform square develops around the noisy site $(i,j)=(L/2,L/2)$, indicating that particles initially located within this region can spread to an increasing number of sites. This expanding region is associated with the flat probability plateau.

The expanding square also shows directly how spreading proceeds when the particle starts away from the noisy site.
Figure~\ref{fig:unitary_offcenter}(b) shows the probability profile of a particle initially localized at displacement $x_0=5$, corresponding to column $j=L/2+5$ of $U(t)$. At short times, the particle remains predominantly localized near its initial position because its coupling to the noise is weak. As the square expands towards this column, the probability profile becomes asymmetric, with the initial peak decreasing and a nearly flat plateau developing around the noisy site.

To characterize the spectral statistics of $U(t)$, we consider the ratio of consecutive eigenphase spacings, a standard measure of local spectral correlations~\cite{atas2013distribution}. Previous studies have shown that the time evolution operators of randomly driven quantum systems can develop spectral correlations characteristic of random-matrix ensembles~\cite{kos2021chaos}. In our model, the fluctuating potential couples eigenstates of the unperturbed Hamiltonian, while the evolution operators associated with successive noise intervals generally do not commute, providing a possible mechanism for the emergence of similar correlations.

Let $\theta_1\leq\cdots\leq\theta_L$ denote the ordered eigenphases of $U(t)$. The ratio of consecutive phase spacings $s_n=\theta_{n+1}-\theta_n$ is defined as~\cite{alessio2014}
\begin{equation}
r_n=\frac{\min(s_n,s_{n-1})}{\max(s_n,s_{n-1})}.
\label{eq:spacing_ratio}
\end{equation}
Figure~\ref{fig:unitary_offcenter}(c) shows the average spacing ratio $\braket{r}$ as a function of time, averaged over eigenphases, AAH phases, and noise realizations. The results show a crossover from Poisson-like statistics at short times, with $\braket{r}\approx0.3863$, toward circular unitary ensemble (CUE) statistics at longer times, characterized by $\braket{r}\approx0.59975$~\cite{Nishigaki2025CUE}. 
This crossover occurs more rapidly for $W=2.5$ than for $W=4.0$, consistent with stronger localization suppressing noise-induced transitions and delaying the development of CUE-like eigenphase correlations.

\section{Discussion and conclusions}
\label{sec:conclusions}

This work investigates how noise acting at a single lattice site induces ultraslow particle spreading in tight-binding lattices with localized eigenstates. Our results corroborate earlier findings of logarithmic spreading in Anderson~\cite{Lezama2021LogarithmicNoiseInduced} and AAH~\cite{Bhakuni2024NoiseInducedAAH} systems and extend them by deriving analytical expressions for the long-time probability profiles and leading RMS spreading coefficients within the classical master equation. We find a central plateau whose expansion is governed by the spatial decay of localized eigenstates. 
Exponential tails lead to logarithmic spreading, with $R(t)\simeq \frac{\xi}{2\sqrt{3}}\log(\gamma t)$ for the AAH model, whereas the factorial tails of Wannier-Stark eigenstates produce asymptotically slower growth, $R(t)\simeq \frac{\log(\gamma t)}{2\sqrt3\operatorname{W}_0\!\left[\frac{F}{2eJ}\log(\gamma t)\right]}$. 

We provide a complementary perspective on the spreading dynamics by examining the Lindbladian spectrum. The spectrum reveals a hierarchy of relaxation rates spanning many orders of magnitude, with nonoscillatory relaxation
modes predominantly diagonal in the energy basis and dominated by
contributions from a few localized Hamiltonian eigenstates.
This gives the relaxation modes a direct spatial interpretation,
while the spacing of their eigenvalues on a logarithmic scale
reflects the distinction between exponential and factorial
localization. For the Stark model, we establish this correspondence
quantitatively by deriving exact antisymmetric and approximate
symmetric CME decay rates that closely reproduce the corresponding
Lindbladian rates.

Beyond Gaussian white noise, we demonstrate the robustness of
ultraslow spreading across different noise types and show
how finite temporal correlations further suppress spreading.
For piecewise-constant noise, the evolution is naturally
expressed as a sequence of unitary propagators. The matrix-element statistics
of the accumulated propagator reveal how the influence of local
noise progressively extends across the lattice, providing a unified
picture of spreading from different initial positions. Its
eigenphase statistics further indicate the emergence of
random-matrix correlations, whose development slows down for
stronger localization.

Our ultraslow spreading laws have interesting parallels in many-body physics. In isolated interacting many-body-localized (MBL) systems after a quench, the entanglement growth law has the same functional form: the growth is logarithmic in the disordered case and sublogarithmic in the Stark case~\cite{znidaric2008,bardarson2012,serbyn2013,huse2014, schulz2019}.  
Another parallel is the logarithmically advancing
thermalization front reported in localized chains subject to
boundary dephasing~\cite{scocco2024thermalizationFront}.

Our work opens up several interesting directions for future study.

(1) \textit{Other types of localization.} 
Some localized systems have an energy-dependent localization length $\xi(E)$,
such as the Anderson model~\cite{Derrida1984}. It would be interesting to generalize
our derivations for such cases.
Within the CME, counting the contributing eigenstates at each energy using the density of states $\nu(E)$ suggests the spreading law
$R(t)\simeq\frac{\log(\gamma t)}{2\sqrt{3}}
\sqrt{\frac{\langle\xi^3\rangle_\nu}
{\langle\xi\rangle_\nu}}$,
where $\langle\cdot\rangle_\nu$ denotes averaging over $\nu(E)$.
A detailed quantitative analysis remains to be done.

Another open direction is to adapt or generalize our  results to systems with algebraically localized eigenstates, such as those found in certain models with power-law hopping~\cite{Mirlin1996,Deng2018}, for which the slow-variation condition underlying our asymptotic CME solution is not satisfied.

(2) \textit{Propagator dynamics.}  We have introduced an alternative visual perspective on the spreading dynamics in terms of the matrix-element statistics of snapshots of the propagator $U(t)$ [Fig.~\ref{fig:unitary_widths}]. However, a comprehensive analysis of these statistics remains to be carried out. This approach could also be useful for analyzing other noise-driven systems.

(3) \textit{Interacting systems and quantum baths.}
A natural extension would be to investigate how interactions
modify the spreading of local density excitations and the
associated relaxation rates, particularly in the presence of
many-body resonances~\cite{morningstar2022,ha2023}.
Another direction would be to replace the prescribed local
noise by a finite quantum bath, allowing the system to influence
the bath dynamics, as motivated by studies of quantum
avalanches~\cite{leonard2023quantumAvalanches}.

(4) \textit{Noise variants.} It would be worthwhile to analyze in similar detail cases of noise being applied to multiple sites. In the limit of global noise acting throughout the lattice, the growth is asymptotically diffusive,  $R(t) \sim \sqrt{t}$~\cite{Bhakuni2024NoiseInducedAAH,Langlett2023}, and the diffusion coefficient may be extracted by analytically solving the CME. One could also consider a local quasiperiodic drive instead of a stochastic potential to investigate possible intermediate behavior between periodic and noisy driving.

\acknowledgments 

AI models from OpenAI and Anthropic were used for assistance with developing the  derivations in App.~\ref{app:master_equation}, coding simulations and figures, and manuscript editing. The authors retain responsibility for the content of the manuscript. RM acknowledges support from the Deutsche Forschungsgemeinschaft via Research Unit FOR 5522 (project-id 499180199), and MH acknowledges support from the Deutsche Forschungsgemeinschaft under grant SFB 1143 (project-id 247310070).

\appendix

\section{Asymptotic solution of the classical master equation}
\label{app:master_equation}

We justify the long-time approximation to the CME populations used in Sec.~\ref{sec:analytics_master_equation}, and derive the corresponding spreading laws for the AAH and Stark models presented in Secs.~\ref{sec:AAH_predictions} and \ref{sec:stark_predictions}.

\subsection{Long-time population dynamics}
\label{app:population_approximation}

We start from the exact integral solution of the CME [Eq.~\eqref{eq:integrating_factor}] for the initial condition $p_n(0)=w_n$,
\begin{equation}
	p_n(t)=w_ne^{-\gamma w_nt}
	+\gamma w_n\int_0^t
	e^{-\gamma w_n(t-\tau)}B(\tau)\,d\tau,
	\label{eq:app_integral_solution}
\end{equation}
where $B(t)=\sum_m w_mp_m(t)$. The proposed long-time approximation [Eq.~\eqref{eq:main_p_0_approx}] is
\begin{equation}
	p_n(t)\simeq\frac{Q_n(t)}{Z(t)},
	\label{eq:app_p_0_approx}
\end{equation}
where $Q_n(t)=1-e^{-\gamma w_nt}$ and $Z(t)=\sum_m Q_m(t)$.

The integral solution in Eq.~\eqref{eq:app_integral_solution} is implicit, since $B(t)$ itself depends on the populations. To approximate an explicit solution, we neglect the initial-condition term and replace $B(\tau)$ with $B(t)$ in the integral, giving
\begin{equation}
	p_n(t)\simeq Q_n(t)B(t).
	\label{eq:app_tilde_p_approx}
\end{equation}
The normalization condition $\sum_n p_n(t)=1$ then gives $B(t)\simeq1/Z(t)$. 

To justify replacing $B(\tau)$ with $B(t)$, we bound the integral term in Eq.~\eqref{eq:app_integral_solution} from below using $B(t)$ and from above using its time average,
\begin{equation}
	\overline B(t)=\frac{1}{t}\int_0^t B(\tau)\,d\tau.
\end{equation}
These bounds will be presented in Eq.~\eqref{eq:app_integral_bounds}. If $\overline B(t)/B(t)\to1$ as $t\to\infty$, the two bounds become asymptotically equivalent, justifying the approximation of the integral for all eigenstates. 

Both bounds rely on the fact that $B(t)$ is nonincreasing. To establish this property, we write the CME in matrix form, $\dot{\mathbf p}=M\mathbf p$, with the generator
\begin{equation}
	M=\gamma\left[\mathbf w\mathbf w^T-\operatorname{diag}(w_n)\right].
\end{equation}
The generator is symmetric and negative semidefinite, since for any real square-summable vector $\mathbf v$, the Cauchy-Schwarz inequality and $\sum_n w_n=1$ give
\begin{equation}
	\mathbf v^TM\mathbf v
	=\gamma\left[
	\left(\sum_n w_nv_n\right)^2-\sum_n w_nv_n^2
	\right]\leq0.
\end{equation}
For the initial condition $\mathbf p(0)=\mathbf w$, we have
\begin{equation}
	B(t)=\mathbf w^T\mathbf p(t)
	=\mathbf w^Te^{Mt}\mathbf w,
\end{equation}
and hence
\begin{equation}
	\dot B(t)=\mathbf u^TM\mathbf u\leq0,
	\qquad \mathbf u=e^{Mt/2}\mathbf w.
\end{equation}
Thus, $B(t)$ is nonincreasing.
As a result,  $B(\tau)\geq B(t)$ for $0\leq\tau\leq t$, which gives a lower bound for the integral in Eq.~\eqref{eq:app_integral_solution}. For the upper bound, we note that $e^{-\gamma w_n(t-\tau)}$ increases with $\tau$, whereas $B(\tau)$ is nonincreasing. Since the two factors have opposite monotonicity, Chebyshev's integral inequality~\cite{FinkJodeit1984} gives an upper bound by replacing $B(\tau)$ with $\overline B(t)$. Together, these give
\begin{equation}
		Q_n(t)B(t)
		\leq\gamma w_n\int_0^t e^{-\gamma w_n(t-\tau)}B(\tau)\,d\tau\leq Q_n(t)\overline B(t).
    \label{eq:app_integral_bounds}
\end{equation}
To bound the full population $p_n(t)$, we also bound the initial-condition term. Using $ue^{-u}\leq1-e^{-u}$ for $u\geq0$ with $u=\gamma w_nt$, we obtain
\begin{equation}
	0\leq w_ne^{-\gamma w_nt}
	\leq\frac{Q_n(t)}{\gamma t}.
\end{equation}
Combining the bounds on the integral and the initial-condition term gives
\begin{equation}
	Q_n(t)B(t)\leq p_n(t)\leq
	Q_n(t)\left[\overline B(t)+\frac{1}{\gamma t}\right].
	\label{eq:app_population_bounds}
\end{equation}

To establish that the population bounds in Eq.~\eqref{eq:app_population_bounds} become asymptotically equivalent, we now determine the long-time behavior of $B(t)$ and $\overline B(t)$. 
Integrating Eq.~\eqref{eq:app_integral_solution} over time, summing over $n$, and using $\sum_n p_n(t)=1$ yields
\begin{equation}
	t-\frac{Z(t)}{\gamma}
	=\int_0^t Z(t-\tau)B(\tau)\,d\tau.
\end{equation}
Since $Z(t)$ is nondecreasing and $B(t)$ is nonincreasing, both factors in the integrand are nonincreasing with $\tau$. Chebyshev's integral inequality therefore bounds the integral divided by $t$ from below by $\overline Z(t)\overline B(t)$, since $Z(t-\tau)$ and $Z(\tau)$ have the same time average over $[0,t]$. An upper bound follows from $Z(t-\tau)\leq Z(t)$. Hence,
\begin{equation}
	\overline Z(t)\overline B(t)
	\leq1-\frac{Z(t)}{\gamma t}
	\leq Z(t)\overline B(t),
	\label{eq:app_average_bounds}
\end{equation}
where $\overline Z(t)=t^{-1}\int_0^t Z(\tau)\,d\tau$.

To evaluate the long-time limit of the bounds in Eq.~\eqref{eq:app_average_bounds}, we first note that $Q_n(t)/t\to0$ for each $n$. Since $0\leq Q_n(t)/t\leq\gamma w_n$ and $\sum_n w_n=1$, the dominated convergence theorem~\cite{Rudin1987} gives $Z(t)/t\to0$.

We now assume that $Z(t)$ is slowly varying, meaning that its relative change under a fixed rescaling of time vanishes at long times:
\begin{equation}
	\lim_{t\to\infty}\frac{Z(ct)}{Z(t)}=1
	\qquad \text{for every }c>0.
	\label{eq:app_slow_varying}
\end{equation}
It then follows that
\begin{equation}
	\frac{\overline Z(t)}{Z(t)}
	=\int_0^1\frac{Z(st)}{Z(t)}\,ds\to1,
\end{equation}
by dominated convergence, since the integrand is bounded by unity. Equation~\eqref{eq:app_average_bounds} therefore gives $\overline B(t)\simeq1/Z(t)$.

By monotonicity, $B(t)$ lies between its averages over $[t,2t]$ and $[t/2,t]$,
\begin{equation}
	2\overline B(2t)-\overline B(t)
	\leq B(t)\leq
	2\overline B(t)-\overline B(t/2).
\end{equation}
Since $Z(t)$ is slowly varying, both bounds are asymptotic to $1/Z(t)$, yielding $B(t)\simeq\overline B(t)\simeq1/Z(t)$.

Substituting these asymptotic expressions into Eq.~\eqref{eq:app_population_bounds} and using $Z(t)/t\to0$, we obtain
\begin{equation}
	p_n(t)=\frac{Q_n(t)}{Z(t)}[1+o(1)],
	\label{eq:app_population_asymptotic}
\end{equation}
where the relative correction vanishes uniformly in $n$ for $w_n>0$, since the bounds in Eq.~\eqref{eq:app_population_bounds} depend on $n$ only through the common factor $Q_n(t)$. 
This establishes the long-time approximation in Eq.~\eqref{eq:main_p_0_approx}, for the initial condition $p_n(0)=w_n$, whenever $Z(t)$ is slowly varying.

On a finite lattice, the slow-variation condition in Eq.~\eqref{eq:app_slow_varying} is automatically satisfied, since $Z(t)$ approaches a constant.

\subsection{Probability profiles in the AAH and Stark models}
\label{app:asymptotic_spreading}

In the remainder of this appendix, we consider the long-time limit on an infinite lattice at fixed model parameters. We first verify the slow-variation condition for $Z(t)$ in Eq.~\eqref{eq:app_slow_varying} for the AAH and Stark models by analyzing the spatial decay of the weights $w_n$.

Using the exponential-envelope approximation for the AAH model and the exact eigenstates for the Stark model, the weights are
\begin{equation}
	w_n=\begin{cases}
		Ce^{-2|n|/\xi}, & \text{AAH},\\[4pt]
		\mathrm{J}_n(2J/F)^2, & \text{Stark}.
	\end{cases}
\end{equation}

Although the weights decay differently in the two models, both give rise to a plateau in $Q_n(t)$. This is clarified later when we approximate $Q_n(t)$ by a piecewise function $Q_n^\text{plat}(t)$ [Eq.~\eqref{eq:app_sharp_plateau}], with an error that can be controlled using the ratio of successive weights. For the exponential weights of the AAH model, $w_{n+1}/w_n=e^{-2/\xi}$ for all $n\geq0$. For the Stark model, $w_{n+1}/w_n\to0$ as $n\to\infty$, as follows from the Bessel-function asymptotics in Eq.~\eqref{eq:bessel_factorial_approx}. Thus, in both models, there exists an integer $n_0\geq0$ and a constant
$0<q<1$ such that $w_n>0$ and
\begin{equation}
    \frac{w_{n+1}}{w_n}\leq q
    \qquad \text{for all } n\geq n_0.
    \label{app:successive_w_bound}
\end{equation}
Both $n_0$ and $q$ can be chosen independently of time. For the AAH exponential weights, we can take $n_0=0$, whereas for the Stark model a nonzero $n_0$ may be required because the Bessel weights can be nonmonotonic at small $|n|$.

At sufficiently long times, $\gamma tw_{n_0}\geq1$.
We define the crossover position $n_{\mathrm c}(t)$
as the largest integer $n\geq n_0$ for which
$\gamma tw_n\geq1$. Since the weights decrease for
$n\geq n_0$, the crossover separates the plateau side
($n_0\leq n\leq n_{\mathrm c}$, $\gamma tw_n\geq1$)
from the tail side ($n>n_{\mathrm c}$, $\gamma tw_n<1$).

To obtain a continuous estimate $n_*(t)$ of the discrete
crossover position $n_{\mathrm c}(t)$, we use the threshold
condition $\gamma tw_{n_*}=1$.
For the exponential weights of the AAH model,
the threshold equation gives
\begin{equation}
    n_*(t)=\frac{\xi}{2}\log(\gamma Ct).
    \label{eq:app_aah_crossover}
\end{equation}

For the Stark model, the Bessel series shows that
Eq.~\eqref{eq:bessel_factorial_approx} has a relative error of
$O(n^{-1})$ at fixed $J/F$. Applying Stirling's formula gives, for
large positive $n$,
\begin{equation}
    -\log w_n=2n\log\left(\frac{Fn}{eJ}\right)
    +\log(2\pi n)+O(n^{-1}).
\end{equation}
Retaining only the leading term, the crossover condition
reduces to $2n_*\log[Fn_*/(eJ)]=\log(\gamma t)$, which yields
\begin{equation}
    n_*(t)=\frac{\log(\gamma t)}
    {2\operatorname{W}_0\left[\dfrac{F}{2eJ}\log(\gamma t)\right]}.
    \label{eq:app_stark_crossover}
\end{equation}

Since the omitted term $\log(2\pi n)$ and the derivative
of the leading term, $2\log(Fn/J)$, both grow as $\log n$,
neglecting this term shifts the crossover position by
only $O(1)$. The restriction to integer lattice indices
also introduces a bounded shift in both models. Thus,
$n_{\mathrm c}(t)=n_*(t)+O(1)$.

To evaluate $Z(t)=\sum_m Q_m(t)$, we approximate $Q_n(t)$ by a sharp
plateau of unit height and vanishing tails,
\begin{equation}
    Q_n^{\mathrm{plat}}(t)=
    \begin{cases}
        1, & |n|\leq n_*(t),\\
        0, & |n|>n_*(t),
    \end{cases}
    \label{eq:app_sharp_plateau}
\end{equation}
which gives $Z(t) \simeq 2 n_*(t)$. We now show, by comparing $Q_n(t)$ with $Q_n^{\mathrm{plat}}(t)$, that this approximation introduces only subleading corrections. On the tail side, starting from $\gamma t w_{n_{\mathrm c}+1}<1$ and applying Eq.~\eqref{app:successive_w_bound} repeatedly gives $w_n\leq q^{n-n_{\mathrm c}-1}w_{n_{\mathrm c}+1}$ for $n>n_{\mathrm c}$. On the plateau side, starting from $\gamma t w_{n_{\mathrm c}}\geq1$ and applying the same bound in the opposite direction gives $w_n\geq q^{-(n_{\mathrm c}-n)}w_{n_{\mathrm c}}$ for $n_0\leq n\leq n_{\mathrm c}$.
Using $1-e^{-u}\leq u$ and $e^{-u}\leq1/u$
for $u>0$, we obtain
\begin{equation}
\begin{aligned}
    Q_n(t)&\leq\gamma t w_n\leq q^{n-n_{\mathrm c}-1},
        && n>n_{\mathrm c},\\
    1-Q_n(t)&\leq\frac{1}{\gamma t w_n}\leq q^{n_{\mathrm c}-n},
        && n_0\leq n\leq n_{\mathrm c}.
\end{aligned}
\label{eq:app_side_bounds}
\end{equation}

As $Q_n^{\mathrm{plat}}(t)$ is defined in terms of $n_*(t)$,
we need to re-express the bounds from Eq.~\eqref{eq:app_side_bounds}
in terms of $n_*$ instead of $n_{\mathrm c}$. Since $n_{\mathrm c}(t)=n_*(t)+O(1)$,
there exists a constant $D$ such that $|n_{\mathrm c}(t)-n_*(t)|\leq D$ at long times.
The bounds therefore only change by a constant prefactor $A=q^{-(D+1)}$,
\begin{equation}
\begin{aligned}
    Q_n(t)&\leq A q^{n-n_*},
        && n>n_*,\\
    1-Q_n(t)&\leq A q^{n_*-n},
        && n_0\leq n\leq n_*.
\end{aligned}
\end{equation}
Combining both bounds, we conclude that for all $|n|\geq n_0$ at sufficiently long times,
\begin{equation}
    |Q_n(t)-Q_n^{\mathrm{plat}}(t)|
    \leq A q^{\left||n|-n_*(t)\right|},
    \label{app:plateau_approx_new}
\end{equation}
where we used reflection symmetry $w_{-n}=w_n$ to replace $n \to |n|$,
extending these bounds to both sides of the plateau.

Equation~\eqref{app:plateau_approx_new} now enables a bound for the difference between
$Z(t) = \sum_n Q_n(t)$ and $\sum_n Q_n^\mathrm{plat}(t)$.
For terms in the sum with $|n|\geq n_0$, the error is bounded by a constant multiple of the convergent geometric series $\sum_{k\geq0}q^k$, giving an $O(1)$ correction. The remaining terms with $|n|<n_0$ also contribute at most an $O(1)$ error, since $n_0$ is independent of time and both profiles take values between zero and one. Hence,
\begin{equation}
    Z(t)=\sum_{|n|\leq n_*(t)}1+O(1)=2n_*(t)+O(1).
    \label{eq:app_asymptotic_sums}
\end{equation}
Substituting Eqs.~\eqref{eq:app_aah_crossover}
and~\eqref{eq:app_stark_crossover} into
Eq.~\eqref{eq:app_asymptotic_sums}, we find that $Z(t)$ grows as
$\log t$ for the AAH model and as $\log t/\log\log t$ for the Stark
model. Both growth laws satisfy the slow-variation condition in
Eq.~\eqref{eq:app_slow_varying}. Thus,
Eq.~\eqref{eq:app_population_asymptotic} holds in both models for
the initial condition $p_n(0)=w_n$.

\subsection{Asymptotic RMS displacement}
\label{app:rms_spreading}

We now derive the RMS spreading laws in Eqs.~\eqref{eq:analytical_rms} and~\eqref{eq:stark_rms_asymptotic}. To justify the $O(1)$ errors, we refine the estimates of $B(t)$ and $\overline B(t)$ to control the relative $o(1)$ correction in Eq.~\eqref{eq:app_population_asymptotic}. To this end, we first show that both $Z(ct)-Z(t)$, for fixed $c>0$, and $\overline Z(t)-Z(t)$ remain bounded at long times.

For both models, the expressions for $n_*(t)$ give a bounded derivative with respect to $\log t$ at sufficiently long times. Thus, for $t\geq\tau$ sufficiently large,
\begin{equation}
	n_*(t)-n_*(\tau)=O[\log(t/\tau)].
\end{equation}
Together with Eq.~\eqref{eq:app_asymptotic_sums}, this gives
\begin{equation}
	Z(t)-Z(\tau)=O[1+\log(t/\tau)].
\end{equation}
Consequently, $Z(ct)=Z(t)+O(1)$ for fixed $c>0$. Averaging over time also gives $\overline Z(t)=Z(t)+O(1)$, since $t^{-1}\int_0^t\log(t/\tau)\,d\tau=1$ and any fixed early-time interval contributes only $O(Z(t)/t)=o(1)$.

Using these results and noting that $1/(\gamma t)=o(1/Z^2(t))$ since $Z(t)=O(\log t)$, Eq.~\eqref{eq:app_average_bounds} gives
\begin{equation}
	\overline B(t)=\frac{1}{Z(t)}+O\!\left(\frac{1}{Z^2(t)}\right).
\end{equation}
The same estimate holds for $B(t)$, as follows from the bounds on $B(t)$ in terms of its time averages and the relation $Z(ct)=Z(t)+O(1)$. Substituting these estimates into Eq.~\eqref{eq:app_population_bounds} yields
\begin{equation}
	p_n(t)=\frac{Q_n(t)}{Z(t)}
	\left[1+O\!\left(\frac{1}{Z(t)}\right)\right],
	\label{eq:app_population_rate}
\end{equation}
where the $O(1/Z(t))$ bound on the relative correction is uniform in $n$ for $w_n>0$.

To obtain the second moment of the eigenstate populations,
we first evaluate $\sum_n n^2 Q_n(t)$ by once again replacing
$Q_n(t)$ with $Q_n^{\mathrm{plat}}(t)$. For $|n|\geq n_0$,
Eq.~\eqref{app:plateau_approx_new} bounds the error by a constant
multiple of $\sum_{k\geq0}(n_*(t)+k)^2q^k$, giving
$O(n_*^2(t))$ by the convergence of geometrically weighted
sums. The remaining terms with $|n|<n_0$ again contribute at most $O(1)$. Thus,
\begin{equation}
    \sum_n n^2Q_n(t)=\sum_{|n|\leq n_{*}(t)}n^2+O(n_{*}^2(t))=\frac{2n_{*}^3(t)}{3}+O(n_{*}^2(t)).
\end{equation}
Combining this with Eqs.~\eqref{eq:app_asymptotic_sums} and~\eqref{eq:app_population_rate}, we obtain the second moment of the eigenstate populations,
\begin{equation}
	\begin{aligned}
		\sum_n n^2p_n(t)
		&=\frac{\sum_n n^2Q_n(t)}{Z(t)}
		\left[1+O\!\left(\frac{1}{Z(t)}\right)\right]\\
		&=\frac{n_*^2(t)}{3}+O(n_*(t)).
	\end{aligned}
\end{equation}

Projecting the eigenstate populations onto the site basis using Eq.~\eqref{eq:population_projection} gives
\begin{equation}
	P(x,t)=\sum_n p_n(t)w_{x-n}.
\end{equation}
Here, we have used the relation $|\braket{L/2+x|\phi_n}|^2=w_{x-n}$, which holds within the exponential-envelope approximation for the AAH model and exactly for the Stark model.
Substituting into Eq.~\eqref{eq:rms_displacement} and setting $r=x-n$ in the inner sum gives
\begin{equation}
	\begin{aligned}
		R^2(t)&=\sum_n p_n(t)\sum_r(n+r)^2w_r\\
		&=\sum_n n^2p_n(t)+\sum_r r^2w_r.
	\end{aligned}
	\label{eq:aah_M2_split}
\end{equation}
The cross term vanishes by reflection symmetry, $\sum_r rw_r=0$, and the remaining terms follow from $\sum_r w_r=1$ and $\sum_n p_n(t)=1$.

The first term of Eq.~\eqref{eq:aah_M2_split} represents the second moment of the energy-basis probability profile, while the second term is the second moment of one localized eigenstate in the site basis. Since the second term is finite and independent of time, it is subleading in $R(t)$. Hence, we obtain
\begin{equation}
	R(t)=\frac{n_*(t)}{\sqrt{3}}+O(1).
\end{equation}
Substituting the expressions for $n_*(t)$ from Eqs.~\eqref{eq:app_aah_crossover} and~\eqref{eq:app_stark_crossover} recovers the RMS growth laws in Eqs.~\eqref{eq:analytical_rms} and~\eqref{eq:stark_rms_asymptotic} for the AAH and Stark models, respectively.

\section{Symmetric relaxation modes of the Stark CME}
\label{app:stark_symmetric_rates}

Since the CME in Eq.~\eqref{eq:master_equation} is linear, its dynamics can be decomposed into relaxation modes about the uniform stationary solution $p_m^{\mathrm{ss}}=1/L$. We therefore consider a single mode of the form $p_m(t)=1/L+v_m e^{\lambda t}$, where $v_m$ are the components of the relaxation eigenvector and $\lambda$ is an eigenvalue of the CME generator. The nonstationary eigenvalues are negative, so these modes decay at long times. Defining $B_v=\sum_m w_m v_m$, we obtain
\begin{equation}
    (\lambda+\gamma w_m)v_m=\gamma w_m B_v.
    \label{eq:stark_population_eigenvalue}
\end{equation}
For $B_v\neq0$, substituting $v_m=\gamma w_m B_v/(\lambda+\gamma w_m)$ into the definition of $B_v$ gives
\begin{equation}
    1=\gamma\sum_m\frac{w_m^2}{\lambda+\gamma w_m}.
    \label{eq:stark_collective_eigenvalues}
\end{equation}
This equation determines the collective CME generator eigenvalues. Since $w_n=w_{-n}$, the corresponding modes satisfy $v_n=v_{-n}$ and are symmetric. The solution $\lambda=0$ corresponds to the steady state, while the nonzero solutions describe symmetric relaxation. The antisymmetric modes have $B_v=0$ and are described separately by Eq.~\eqref{eq:stark_antisymmetric_rate}.

To obtain an approximate analytical expression, consider a symmetric mode primarily associated with the eigenstates localized at $\pm n$, with equal amplitudes $v_n=v_{-n}=a$. If the $2n-1$ eigenstates between this pair have much larger weights at the noisy site, such that $\gamma w_m\gg|\lambda|$ for $|m|<n$, Eq.~\eqref{eq:stark_population_eigenvalue} gives approximately equal amplitudes $v_m\simeq B_v\simeq b$ in this region. This is closely related to the formation of the central population plateau discussed in Sec.~\ref{sec:classical_master_equation}. In both cases, eigenstates strongly coupled to the noisy site respond rapidly to the common weighted population, leading to nearly equal populations in the evolving distribution and nearly equal amplitudes in the relaxation mode. We further assume that contributions from eigenstates with $|m|>n$ are negligible.

Since the CME conserves total probability, the amplitudes of a nonstationary mode must sum to zero. Under these assumptions,
\begin{equation}
    2a+(2n-1)b\simeq0,
    \qquad
    b\simeq-\frac{2a}{2n-1}.
    \label{eq:stark_symmetric_compensation}
\end{equation}
Using $s_n(t)=2/L+2ae^{\lambda t}$ and $B(t)\simeq1/L+be^{\lambda t}$ in Eq.~\eqref{eq:stark_symmetric_population}, we obtain
\begin{equation}
    \lambda a\simeq\gamma w_n(b-a).
    \label{eq:stark_symmetric_eigenvalue_step}
\end{equation}
Substituting Eq.~\eqref{eq:stark_symmetric_compensation} then yields
\begin{equation}
    \lambda\simeq-\gamma w_n\frac{2n+1}{2n-1},
    \label{eq:stark_symmetric_rate_appendix}
\end{equation}
recovering Eq.~\eqref{eq:stark_symmetric_rate}.

This approximation requires that the eigenstates between the selected pair respond much faster than the collective mode and that contributions from more distant eigenstates are negligible. These conditions are increasingly well satisfied in the factorial tails
of the Stark weights, but are not guaranteed for all eigenstates.

\bibliography{citations}

\end{document}